\documentclass[sigplan,10pt,nonacm]{acmart}

\usepackage{xspace}
\usepackage{subcaption}

\usepackage{listings}
\usepackage{balance}
\usepackage{tikz}
\usetikzlibrary{patterns}
\usepackage{multirow}
\usepackage{colortbl}
\usepackage{tabularx}

\graphicspath{{figures/pdf/}}

\newif\ifarxiv
\arxivtrue
\ifarxiv
\newcommand{\papertitle}{Lightning-Speed Futexes}
\newcommand{\sys}{our approach\xspace}
\newcommand{\bigsys}{Our approach\xspace}
\newcommand{\alttext}[2]{#2}
\newcommand{\ticketgate}[1]{\textsc{ticket}}
\newcommand{\bigticketgate}[1]{\textsc{Ticket}}
\newcommand{\queuegate}[1]{\textsc{q\mbox{}ueue}}
\newcommand{\bigqueuegate}[1]{\textsc{Queue}}

\else
\input{version-submission}
\fi

\newcommand{\ncpu}{\ensuremath{N_{\mathrm{cpu}}}}

\usepackage{ifthen}
\newboolean{showcomments}
\setboolean{showcomments}{true}
\ifthenelse{\boolean{showcomments}}
{ \newcommand{\mynote}[2]{\textcolor{red}{
    \fbox{\bfseries\sffamily\scriptsize#1}
    {\small$\blacktriangleright$\textsf{\emph{#2}}$\blacktriangleleft$}}}}
{ \newcommand{\mynote}[2]{}}

\newcommand{\code}[1]{\texttt{#1}}

\definecolor{codegray}{gray}{0.35}
\definecolor{diffadd}{rgb}{0.00,0.45,0.10}
\definecolor{diffdel}{rgb}{0.70,0.05,0.05}
\definecolor{nasup}{RGB}{178,24,43}
\definecolor{nasdown}{RGB}{33,102,172}
\lstdefinestyle{diff}{
  morecomment=[f][\color{diffadd}]{+},
  morecomment=[f][\color{diffdel}]{-},
}
\setcopyright{none}
\acmConference[EuroSys '27]{Twenty-Second European Conference on Computer
  Systems}{2027}{TBD}
\acmYear{2027}
\begin{document}

\title{\papertitle}
\author{Jean-Pierre Lozi}
\author{Julia Lawall}
\affiliation{\institution{Inria}\city{Paris}\country{France}}

\begin{abstract}
In the Linux kernel, the futex primitive lets one or several threads sleep
until another thread wakes them up. Futexes can be used to implement
barriers, in which a futex wake-all is used to release all waiting threads.
A wake-all is performed serially: the waker first waits on the lock that
protects the list of sleeping threads, behind the threads it is about to
wake, then walks a list of threads to collect the threads, and finally
wakes them one at a time. We propose \alttext{\sys, which}{an approach
  that} improves the performance of all three steps. \bigsys places an {\em
  abort gate} in front of the lock, an admission stage that allows the
waker to abort, in constant time, the lock acquisitions queued ahead of it;
the waker then detaches the full set of waiters in one step instead of
collecting them one by one; and finally it parallelizes the wake-ups by
recruiting each woken thread to wake further threads. We implement \sys in
the futex subsystem of Linux 6.19.  On six Intel, AMD, and ARM servers,
\sys speeds up the barrier-intensive NAS kernels by 1.3$\times$ to
1.9$\times$ on geometric mean, depending on the input class, and 45
barrier-heavy applications by 2.1$\times$ on geometric mean, with peak
speedups of 4.4$\times$ and 6.2$\times$.
\end{abstract}

\maketitle

\section{Introduction}

A futex is a user-level synchronization primitive that allows a {\em waiter}
thread to sleep while waiting for an event, and a {\em waker} thread to wake
one or more waiters when the event occurs.  Common use cases include a waker
waking a single waiter ({\em wake-1}), in the implementation of a lock, and a
waker waking all waiters ({\em wake-all}), in the implementation of a barrier.
Because causing a thread to sleep or wake requires direct interaction with the
OS thread scheduler, the implementation of a futex straddles the user-kernel
boundary, with a counter, representing the futex state, being maintained at
user level, and the set of waiting threads being maintained in the kernel.

\begin{figure}[t]
\centering
\includegraphics[width=\columnwidth]{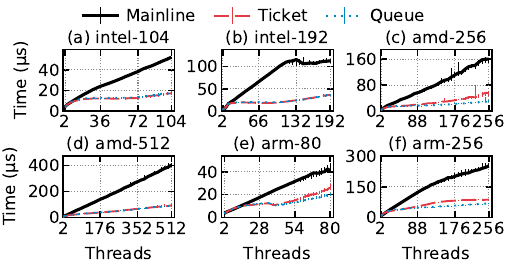}
\caption{Time per \code{pthread} barrier: mainline Linux 6.19 against \sys's
two variants, on six machines. Numbers in the machine names indicate the number
of CPUs (hardware threads).}
\label{barrier}
\end{figure}

When a futex is used to implement a lock or barrier, it implies that
waiters for the lock or barrier may sleep.  Sleeping waiters incur a delay
on every wakeup, but resist performance collapse in the case of
oversubscription, as a sleeping waiter cannot preempt the thread on the
critical path.  On the other hand, spinning waiters can react quickly to a
wake, but are vulnerable to preemption, or to preempting the waker, both of
which can severely degrade performance.  These risks have led to variants
like spin-then-park, in which a waiter spins for a bounded amount of time
before sleeping; the spin duration is a heuristic, and no static setting of
it performs well across subscription levels~\cite{laforet2025flexguard}.
Less attention has been paid to understanding the costs of sleeping and
waking threads, in particular in the wake-all case.

The futex wake-all path has kept its original structure since futexes were
introduced in 2002~\cite{franke2002futex}: it wakes the waiting threads one
at a time.  The machines it runs on, meanwhile, have grown from a few cores
to hundreds of hardware threads.  The cost of a wake-all grows with the
number of threads to wake; negligible two decades ago, it is becoming a
bottleneck on the large multicores of today, and it will keep growing with
core counts.  \autoref{barrier} shows this cost on a variety of x86 and ARM
machines (\autoref{tab:machines}), where a set of threads repetitively
cross barriers, with no work between crossings. In this scenario, the time
per barrier increases with the number of threads, from two threads to a
full machine, by a factor of 11 to 63 depending on the machine.

Studying the Linux kernel futex wake-all implementation reveals two main
sources of overhead.  First, as multiple threads may perform futex
operations concurrently, the waker must acquire a lock associated with the
kernel-level structure recording the set of waiting threads.  In this, the
waker competes with threads that are trying to wait on the futex, and the
waker is typically behind them, thus incurring a delay that is linear in the
number of those threads.  Second, the waker must collect the threads to
wake, and then prepare them for wakeup, i.e., select a destination CPU for
each thread and add the thread to the corresponding runqueue, incurring an
overhead linear in the number of waiting threads.

To address these overheads, we propose \alttext{\sys, a}{a} redesign of the
futex wake-all path.  To address the need for the waker to wait behind
threads that no longer need to wait, we move the acquisition of the lock
inside an {\em abort gate}: an admission stage in front of the lock,
allowing a wake-all to abort every acquisition queued ahead of its own, in
constant time.  Indeed, in the wake-all case, as soon as the waker invokes
futex wake at the user level, the remaining pending waiters no longer need
to wait on the futex, and thus no longer need to acquire the lock. Aborting
these waiters' lock acquisitions allows the waker to take the lock
immediately, and thus immediately access the threads that are already
sleeping on the futex. To address the need to pass over the list of waiters
to collect the relevant ones, we use a flag to detect the common case where
all waiters are waiting for the same futex, making it possible to collect
them all in a single operation. To address the linear wakeup of the sleeping
threads, we introduce a parallel wakeup, in which sleeping threads are
recruited to wake up other threads after the sleeping threads themselves
have been woken up.  This forms a tree of wakers, giving a log-time
complexity.

We evaluate the performance of barriers on OpenMP applications, as the OpenMP
framework systematically introduces barriers to implement parallel regions. On
six Intel, AMD, and ARM servers, our changes speed up the barrier-intensive NAS
kernels by 1.3$\times$ to 1.9$\times$ on geometric mean, depending on the input
class, and 45 barrier-heavy applications from Rodinia, GAPBS, oneDNN, and five
HPC proxy applications by 2.1$\times$ on geometric mean, with peaks of
4.4$\times$ and 6.2$\times$.  On applications with a lower rate of barriers,
performance is unchanged.  Sleeping barriers under \sys reach 78\% of the
performance of spinning waiters, while remaining more robust to
oversubscription.

In summary, our main contributions are:
\begin{itemize}
\item We introduce {\em abort gates}, which augment the lock protecting the
kernel's waiter lists. These gates enable a wake-all to abort, in constant time, the queued lock
acquisitions of the waiters that the wake-all is about to wake, whose waits
have become unnecessary.  We present two gate variants that provide this
operation without the complexity of general abortable
locks~\cite{scott2001abortable}: \ticketgate{} and \queuegate{}; the latter trades
memory for performance.
\item We introduce a parallel wake-up mechanism for futexes: the threads first
woken by a wake-all wake the remaining sleeping threads in turn, which reduces
the wake-up step's critical path from linear to logarithmic in the number of
waiters.  A constant-time bulk detach of the waiter list removes the linear
collection step.
\item We implement both mechanisms in Linux 6.19, preserving the futex
  interface and semantics.  On six Intel, AMD, and ARM servers, \sys
  reduces the time per barrier of our microbenchmark (\autoref{barrier}) by
  up to 8.7$\times$ when using all hardware threads, speeds up 45
  barrier-heavy applications by 2.1$\times$ on geometric mean and the
  barrier-intensive NAS kernels by up to 4.4$\times$, and does not degrade
  futex workloads that never perform a wake-all.
\end{itemize}

The rest of this paper is organized as follows. \autoref{sec:background}
presents background on futexes, barriers, and the cost of wake-all.
\autoref{sec:design} presents \alttext{the \sys}{our} approach and
\autoref{sec:impl} its implementation in the Linux kernel. \autoref{sec:eval}
evaluates \sys on microbenchmarks and applications. Finally,
\autoref{sec:related} presents related work and \autoref{sec:conclusion}
concludes.

\section{Background}
\label{sec:background}

This section describes how the Linux kernel implements futexes and the
trade-off between spinning and blocking for barrier waiters.  It then breaks
down the cost of a wake-all into the three sequential steps that \sys
addresses.

\subsection{Futexes in the Linux kernel}
\label{sec:futexes}

A futex is represented at user level by a 32-bit word, which is used to
store information necessary to implement the fast path of a lock or barrier
operation at the user level.  Waiting on a futex and waking the tasks
waiting on a futex are carried out at the kernel level.  For this, the
kernel has to maintain the list of tasks waiting on each futex.  As the
kernel has no a priori knowledge of the number of futexes, but needs to be
able to access rapidly the set of waiting tasks for a given
futex, it stores the tasks waiting on a futex in a hash table,
indexed by a hash of the futex's user-level address.  While the use of a
hash table provides efficient access to the relevant hash bucket, it
introduces the possibility of collisions, when multiple futex addresses
hash to the same hash bucket.  Each waiter is thus represented by a small
record, allocated on the waiter's kernel stack, that carries a {\em key},
obtained from the hash of the futex's user-level address, identifying its
futex, and a bitset that can restrict which wake-ups it accepts.  Since
Linux 6.17~\cite{siewior2025futexhash}, each process has a private hash
table of buckets for its process-private futexes.  As the process creates
threads, this hash table is replaced by a new one of size the next power of
two, and any threads waiting in the existing hash table are moved to the
new one.  A global hash table is used for futexes that are shared between
processes.

\paragraph{Waiting.}  \code{FUTEX\_WAIT} takes the futex address and a
caller-chosen value, normally the one the caller last read from the futex word.
The kernel acquires the lock protecting the associated hash bucket, rereads the
futex word, and, if the current value differs from the provided caller-chosen
value, returns immediately to user space: the word has changed since the caller
read it, so the wake the caller means to sleep for may already have been
issued, and sleeping at this point could mean never being woken.  On the other
hand, if the two values are still the same, the kernel enqueues the waiter's
record and puts the caller to sleep.  A waiter that gives up, on a timeout or a
signal, reacquires the bucket lock and removes itself from the list.  Because
the record lives on the waiter's stack, it vanishes when the waiter returns.
The record is therefore only ever accessed under the bucket lock; the waker's
last access to a record clears the record's pointer to its bucket, and the
woken waiter waits for that final store before it returns.

\paragraph{Waking.}  \code{FUTEX\_WAKE} takes the futex address and a count $n$
of waiters to wake.  The kernel acquires the bucket lock, walks the list to
collect the matching waiters, up to $n$ of them, removes them from the bucket's
list, releases the lock, and wakes the collected threads one by one.  Linux
also provides {\em requeue}, used by condition variables: a broadcast moves all
but one waiter from the condition variable's futex to the mutex's futex instead
of waking them, so that they wake one at a time as the mutex is released; a
requeue locks the two buckets at once.  A barrier is the wake-all case, $n =
\code{INT\_MAX}$: in glibc's \code{pthread\_barrier\_wait}, the last thread to
arrive updates the barrier word and then issues a single wake-all for the
waiters of the current phase. Because the
word is updated before the wake-all is issued, any concurrent
\code{FUTEX\_WAIT} that has not yet enqueued its waiter record when the
wake-all runs will reread the word, find it changed, and return to user space
rather than sleep; \sys's abort gate relies on this property
(\autoref{sec:skip}).

\subsection{Spinning and blocking barriers}
\label{sec:spinblock}

\looseness-1
Sleeping in the kernel is not the only way to wait: a barrier can also make its
waiters spin in user space.  A release then costs a single store to the barrier
word and no kernel work, but every spinning waiter occupies a CPU, and under
oversubscription a spinner can preempt a thread on the critical path, severely
degrading performance (\autoref{sec:oversub}).  Sleeping waiters are robust to
oversubscription, but a release then pays the cost of the kernel wake path,
which grows with the number of waiters to wake.  OpenMP runtimes compromise: a
waiter spins for a configurable time before it sleeps
(\code{OMP\_WAIT\_POLICY}, \code{KMP\_BLOCKTIME}).  The default budgets are
essentially arbitrary; the best ones depend on the workload and the machine,
and recent work shows that no static budget suits all
situations~\cite{laforet2025flexguard}.  \bigsys takes the other route: rather
than tune when to block, it makes blocking cheap.

\subsection{The cost of wake-all}
\label{sec:wakecost}

To study the cost of wake-all, we have developed a microbenchmark.  It runs 2
to $n$ threads, where $n$ is the number of hardware threads on the machine
(\autoref{tab:machines}). All threads repeatedly cross {\tt pthread} barriers,
all of which are mapped to the same hash bucket, and the threads perform no
other work: the cost is thus dominated by the bucket lock. The results are
shown in \autoref{barrier}. As the number of threads increases, the Linux
mainline's time per barrier grows by a factor of 11 to 63, depending on the
machine, while for \sys, the time grows by a factor of 4 to 16.

\begin{figure}
\centering
\includegraphics[width=\linewidth]{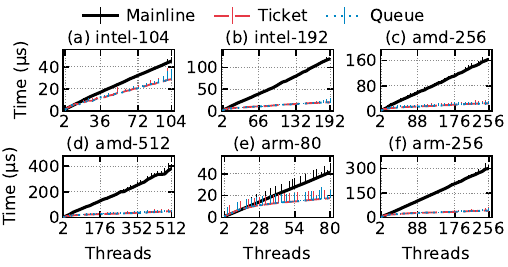}
\caption{Time per \code{pthread} barrier in the microbenchmark when one thread
does 1\,ms of work between barriers, allowing the other waiting threads to
sleep.}
\label{fig:barrier2}
\end{figure}

\autoref{fig:barrier2} repeats the experiment with one change: a thread works
for 1\,ms between each barrier, and as it is the last to arrive at each
barrier, it always performs the wake-all operation. While this thread waits,
the other threads have time to fall asleep, and every wake-all must wake $n -
1$ sleeping threads.  The reported time per barrier excludes the 1\,ms of work
between each barrier.  In this regime, the abort gate (\autoref{sec:skip}) does
not help: the waiters enqueue themselves in the bucket's waiter list and sleep
long before the wake-all, so the waker finds no queued acquisitions to cancel.
The whole cost is thus the serial wake-up of the $n-1$ sleepers. Mainline's
growth reaches a factor of 33 to 167, depending on the machine, against 8 to 22
for \sys.

\autoref{fig:serialwake}~(a) breaks down the waker's timeline, revealing three
costs:

\begin{figure}
\centering
\resizebox{\linewidth}{!}{%
\begin{tikzpicture}[x=1pt,y=0.85pt,font=\scriptsize,
  every node/.append style={text height=1.35ex,text depth=.25ex}]
\node[anchor=west] at (0,96) {(a) Linux};
\node[anchor=west] at (0,68) {(b) Abort gate};
\node[anchor=west] at (0,28) {(c) \sys};
\begin{scope}[xshift=14pt]
\draw[pattern=north east lines] (60,88) rectangle (130,100);
\node[fill=white,inner sep=1pt] at (95,94) {Lock queue};
\draw (130,88) rectangle (152,100) node[midway] {Walk};
\foreach \i in {0,...,5}
  \draw (152+\i*12,88) rectangle (164+\i*12,100) node[midway] {w};
\node[anchor=east] at (229,81) {$n-1$ serial wake-ups};
\draw (60,60) rectangle (74,72);
\node[anchor=east] at (59,51) {Abort};
\draw[->] (60,53) -- (64,59);
\draw (74,60) rectangle (96,72) node[midway] {Walk};
\foreach \i in {0,...,5}
  \draw (96+\i*12,60) rectangle (108+\i*12,72) node[midway] {w};
\draw (60,20) rectangle (74,32);
\node[anchor=east] at (59,11) {Abort};
\draw[->] (60,13) -- (64,19);
\draw (74,20) rectangle (84,32);
\node[anchor=north] at (79,13) {Detach};
\draw[->] (79,12) -- (79,19);
\draw (84,20) rectangle (96,32) node[midway] {w};
\draw (96,24) rectangle (108,36) node[midway] {w};
\draw (96,12) rectangle (108,24) node[midway] {w};
\draw (108,28) rectangle (120,40) node[midway] {w};
\draw (108,16) rectangle (120,28) node[midway] {w};
\draw (108,4) rectangle (120,16) node[midway] {w};
\node[anchor=west] at (124,22) {Woken threads help};
\draw[->] (60,-4) -- (229,-4) node[anchor=north east,yshift=1pt,font=\scriptsize] {time};
\end{scope}
\end{tikzpicture}%
}
\caption{A wake-all waking $n-1$ sleeping waiters, as when the last of $n$
threads releases a barrier (waker's timeline).  (a)~Linux: the waker queues on
the bucket lock behind the pending insertions of the very waiters it is about
to wake, walks the list, and performs $n-1$ wake-ups (denoted `w'), all
sequentially.  (b)~The abort gate (\autoref{sec:skip}) aborts the queued
acquisitions in constant time, but the wake-ups remain serial.  (c)~\sys\
detaches the waiter set in constant time and recruits wakees to wake the rest
(\autoref{sec:parallel}).}
\label{fig:serialwake}
\end{figure}
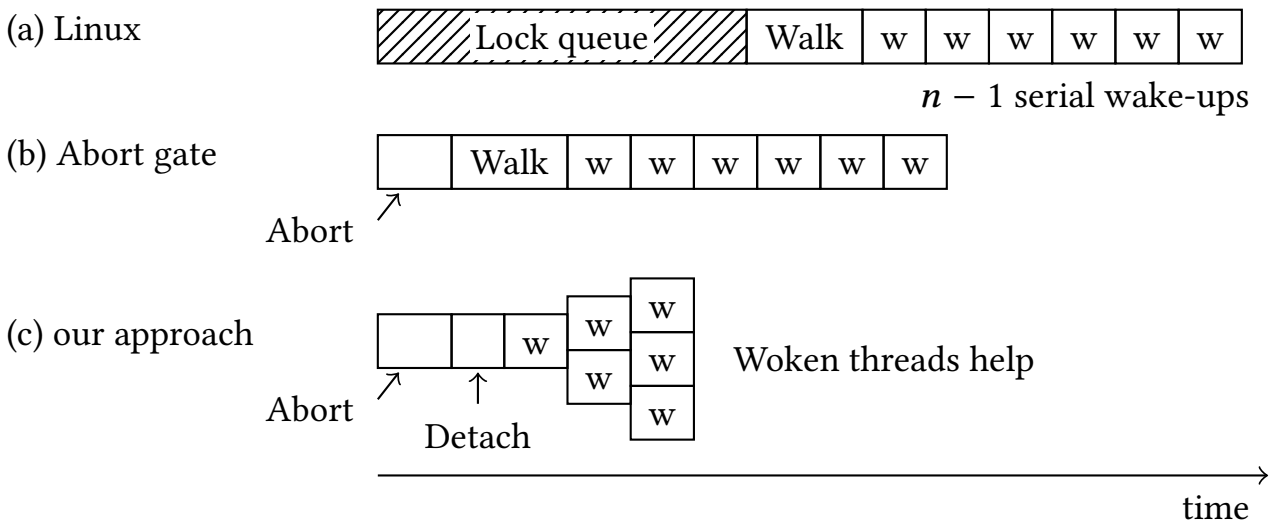

\begin{enumerate}
\item The waker must acquire the bucket lock. As the lock is FIFO, it waits
behind any earlier waiter not yet holding the lock, and behind any other user
of the bucket in the same situation.
\item The walk of the waiter list that collects the threads to wake runs under
the bucket lock and is linear in the number of waiters the bucket holds.
\item The waker then wakes the collected threads sequentially, selecting a
destination CPU for each thread, and making the thread runnable on that CPU.
\end{enumerate}

Cost 1 grows with the number of waiters racing the waker for the lock, cost 2
with the number of waiters in the bucket, and cost 3 with the number of threads
to wake.  \bigsys's abort gate removes cost 1: the waker aborts the queued
acquisitions instead of waiting behind them on the bucket lock, and reaches the
bucket's waiter list in constant time (\autoref{fig:serialwake}~(b),
\autoref{sec:skip}).  We address the two other costs by replacing the walk
(cost 2) with a constant-time bulk detach and parallelizing the wake-ups (cost
3) by recruiting the woken threads to wake other threads
(\autoref{fig:serialwake}~(c), \autoref{sec:parallel}).

\section{\alttext{The \sys Approach}{Our Approach}}
\label{sec:design}

\bigsys addresses the costs of \autoref{sec:wakecost} with three cooperating
mechanisms.  To avoid the need for the waker to wait behind the threads that it
is trying to wake up, \sys introduces an {\em abort gate} on the bucket lock,
allowing a wake-all to abort the acquisition attempts of all previous waiters.
To avoid the linear-time collection of waiters, \sys keeps track of whether all
waiters have the same key and bitset, and detaches them from the bucket in
constant time on a compatible wake-all in this case.  To shorten the linear
wakeup of waiters, \sys recruits woken threads to wake other sleeping waiters,
in parallel, thus reducing the cost from linear to logarithmic.  These changes
preserve the futex interface and semantics.  Priority inheritance, requeue,
\code{io\_uring}, and partial wakes run the unmodified code. Furthermore, only
the buckets of the per-process private tables use the new mechanisms.  The
global table, which serves the futexes shared between processes, is left
unmodified.

\subsection{Abort gates}
\label{sec:skip}

We design abort gates that wrap queued wait operations, making it possible for
wake-all operations to abort them, in constant time. An abort gate removes cost
1 of \autoref{sec:wakecost}, the cost that dominates \autoref{barrier}: a
wake-all queues on the bucket lock behind up to $n - 1$ acquisitions by the
very waiters it is about to wake.  These acquisitions serve no purpose: the
waiters still queued on the lock never need to insert themselves into the
waiter list, because the futex word has already changed
(\autoref{sec:futexes}), so each of them, once served, would find the word
changed and return to user space.  Aborting through an abort gate is safe even
for a waiter whose futex word has not changed, such as a waiter of another
futex that hashes to the same bucket, because an aborted waiter revalidates the
word and, if it must still wait, retries.

\paragraph{Rationale.} Placing an abort gate in front of the kernel's
qspinlock, rather than replacing the qspinlock itself with an abortable
lock~\cite{scott2001abortable,scott2002nonblocking}, has three benefits. First,
to limit any potential overhead of the gate to the operations where the gate
may be helpful, only an enqueue of a waiter and a wake-all go through the gate;
every other operation acquires the qspinlock directly and runs the unmodified
code. Second, to further avoid incurring overhead on wait operations that are
not subsequently targeted by a wake-all, the gate can be activated and
deactivated per bucket, and only the buckets that have recently performed a
wake-all pay the gate's potential overhead (\autoref{sec:hashbucket}).  Third,
to avoid waiter starvation, an aborted acquisition retries on the qspinlock,
where no wake-all can abort it, so an acquisition is aborted at most once, and
repeated wake-alls cannot starve a waiter.

\paragraph{Design.}
\label{sec:gates}

The gate is an admission stage in front of the qspinlock (\autoref{lst:gate}):
Threads wait their turn in the gate's queue, and are admitted to the qspinlock
one at a time; a wake-all can abort every thread waiting in the queue. A thread
acquiring the bucket lock first attempts to obtain the qspinlock directly, with
a single compare-and-swap that succeeds when the qspinlock is free
(line~\ref{li:gtry}): an uncontended acquisition thus takes the same fast path
as in mainline. On failure, the thread waits for its turn in the queue
(line~\ref{li:gcond}). A waiter that a wake-all aborts leaves the gate without
holding the lock (line~\ref{li:gfail}); it revalidates the futex word and
returns to user space, or acquires the qspinlock directly when the wake-all was
for another futex sharing the bucket (not shown in the listing). A thread whose
turn arrives acquires the qspinlock (line~\ref{li:gts}) and leaves the queue
(line~\ref{li:grel}) before running its critical section, so the queue's next
handover overlaps the critical section; the gate can even improve performance
when the queue's handover is slower than the qspinlock's
(\autoref{sec:hashbucket}).  A wake-all aborts the queued acquisitions first,
in constant time, and then acquires the qspinlock like a waiter.  Finally, a
bucket's gate is activated by the bucket's first bulk detach
(\autoref{sec:parallel}), and it is deactivated, aborting the queued waiters,
by a waiter that enters it more than $\lambda\ncpu$ contended entries after the
bucket's most recent bulk detach; $\ncpu$ is the machine's number of CPUs and
$\lambda$, the linger factor, defaults to four.

\begin{lstlisting}[float=b, caption={The abort gate's wait path.  \code{qspin}
is the existing qspinlock protecting the bucket; \code{queue} is the waiter
queue of an abortable lock, \ticketgate{} or \queuegate{}.}, label={lst:gate}]
bool waiter_gate_enter(struct gate *g) {
	if (spin_trylock(&g->qspin)) /* mainline fast path */(*@\label{li:gtry}@*)
		return true;
	if (!cond_lock(&g->queue))(*@\label{li:gcond}@*)
		return false; /* aborted by a wake-all */(*@\label{li:gfail}@*)
	spin_lock(&g->qspin);(*@\label{li:gts}@*)
	unlock(&g->queue); /* let the next thread advance */(*@\label{li:grel}@*)
	return true;
}
\end{lstlisting}

\subsubsection{The \ticketgate{} gate:}
\label{sec:ticketgate}

\leavevmode{\bfseries\itshape Rationale.}
The gate must allow a wake-all operation to stop all queued waiters in constant
time.  A design based on keeping waiters in a linked list, such as Linux's
qspinlock, cannot achieve this goal. In such a design, each waiter spins on its
own list node, and stops spinning when its predecessor writes to that node.
Aborting all waiters would therefore mean (i)~walking the list and writing to
every node to signal threads that they have been aborted or (ii)~letting all
waiters remove themselves from the list concurrently, as would be allowed by
existing generic abortable lock
designs~\cite{scott2001abortable,scott2002nonblocking}. However, (i)~costs
$O(n)$ cache misses, similarly to Linux's design without aborts, where $n$
threads acquire the lock and release it instantly, and (ii)~relies on complex
algorithms that are designed to let waiters leave the queue independently, and
produces a costly storm of competing concurrent atomic operations when all
previous waiters are aborted as in our use case (\autoref{sec:related}). The
\ticketgate{} gate is instead based on a ticket lock, which has no list.  In a
ticket lock, waiters take numbered tickets from a counter, and they all spin on
a second counter, \code{serving}, which holds the number of the ticket being
served.  To abort the waiters, it is enough to move \code{serving} past their
tickets: each waiter sees that \code{serving} has passed the waiter's ticket
and stops spinning by itself.

\paragraph{Design.}
Alongside the ticket lock's two counters, the ticket dispenser and
\code{serving}, \bigticketgate{} adds a third field, \code{skip\_to}, in which
a wake-all publishes the ticket it has just taken. The next release moves
\code{serving} directly to \code{skip\_to}, rather than to the next ticket.
This single write aborts every waiter in between, and it serves the wake-all,
whose ticket \code{skip\_to} holds: the wake-all waits for at most one
handover, however many waiters it aborted.

\autoref{lst:ticketgate} shows the algorithm.  \bigticketgate{} has three
fields (lines \ref{li:struct} to \ref{li:structend}): \code{next\_\allowbreak
ticket}, the ticket dispenser; \code{serving}, the ticket currently served; and
\code{skip\_to}, the highest ticket published by an abort.  \code{wait\_for()}
(lines \ref{li:wf} to \ref{li:wfend}) spins on \code{serving} until it reaches
ticket \code{t}, which means the acquisition succeeded (line \ref{li:acq}), or
passes it, which means the acquisition was aborted (line \ref{li:abort}).
\code{skip\_to\_max()} (lines \ref{li:stm} to \ref{li:stmend}) raises
\code{skip\_to} to \code{t} with a compare-and-swap loop, so \code{skip\_to}
only ever increases.  \code{cond\_lock()}, the waiters' abortable acquisition,
obtains a ticket and waits for it (lines \ref{li:cl} to \ref{li:clend}).
\code{abort\_and\_lock()}, the wake-all's acquisition, draws a fresh ticket and
publishes it in \code{skip\_to}, aborting every acquisition with an earlier
ticket, then waits for its own ticket (lines \ref{li:al} to \ref{li:alend}).
Finally, \code{unlock()} (lines \ref{li:ul} to \ref{li:ulend}) advances
\code{serving} to \code{t + 1}, or to \code{skip\_to} when it is higher,
handing the lock to the next waiter in line or, past the aborted waiters, to
the wake-all.

\begin{lstlisting}[float=t, caption={The \ticketgate{} gate (simplified).
Tickets are 64-bit and compared using wrap-around-safe arithmetic; each {\tt
ticket\_lock} field is padded to a full cache line (not shown).},
label={lst:ticketgate}]
struct (*@\ticketcode@*)_lock {(*@\label{li:struct}@*)
  atomic64_t next_ticket; /* next to hand out */(*@\label{li:fields}@*)
  u64        serving;     /* ticket served */(*@\label{li:serving}@*)
  atomic64_t skip_to;     /* highest abort */
};(*@\label{li:structend}\vspace{2.5pt}@*)
/* Spin until ticket t is served or passed. */(*@\label{li:wf}@*)
bool wait_for(struct (*@\ticketcode@*)_lock *l, u64 t) {
  while (true) {
    u64 s = smp_load_acquire(&l->serving);(*@\label{li:load}@*)
    if (s == t) return true;(*@\label{li:acq}@*)
    if (ticket_after(s, t)) return false;(*@\label{li:abort}@*)
    cpu_relax();(*@\label{li:relax}@*)
  }
}(*@\label{li:wfend}\vspace{2.5pt}@*)
/* Raise skip_to to t; it only increases. */(*@\label{li:stm}@*)
void skip_to_max(struct (*@\ticketcode@*)_lock *l, u64 t) {
  u64 s = atomic64_read(&l->skip_to);(*@\label{li:sread}@*)
  while (ticket_after(t, s))
    if (try_cmpxchg(&l->skip_to, &s, t))(*@\label{li:scas}@*)
      return;
}(*@\label{li:stmend}\vspace{2.5pt}@*)
/* Waiter side: acquire, or fail if aborted. */(*@\label{li:cl}@*)
bool cond_lock(struct (*@\ticketcode@*)_lock *l, u64 *t) {
  *t = fetch_inc(&l->next_ticket);(*@\label{li:draw}@*)
  return wait_for(l, *t);(*@\label{li:ret}@*)
}(*@\label{li:clend}\vspace{2.5pt}@*)
/* Wake-all: acquire, aborting all earlier tickets. */(*@\label{li:al}@*)
bool abort_and_lock(struct (*@\ticketcode@*)_lock *l, u64 *t) {
  *t = fetch_inc(&l->next_ticket);(*@\label{li:wdraw}@*)
  skip_to_max(l, *t);(*@\label{li:pub}@*)
  return wait_for(l, *t); /* false: aborted */(*@\label{li:wait}@*)
}(*@\label{li:alend}\vspace{2.5pt}@*)
void unlock(struct (*@\ticketcode@*)_lock *l, u64 t) {(*@\label{li:ul}@*)
  u64 next = t + 1;(*@\label{li:succ}@*)
  u64 s = atomic64_read(&l->skip_to);(*@\label{li:rd}@*)
  if (ticket_after(s, next)) next = s;(*@\label{li:max}@*)
  smp_store_release(&l->serving, next);(*@\label{li:rel}@*)
}(*@\label{li:ulend}@*)
\end{lstlisting}

\subsubsection{The \queuegate{} gate:}
\label{sec:queuegate}

\leavevmode{\bfseries\itshape Rationale.}
While ticket-based designs can be efficient on smaller
machines~\cite{david2013everything}, they do not scale to machines with many
cores.  All of \ticketgate{}'s waiters spin on \code{serving}, and
\code{serving} changes at every handover, so every handover invalidates the
copy of \code{serving} in the cache of every waiter: the more waiters, the more
expensive the handover (\autoref{sec:hashbucket}).  This broadcast is what
caused Linux to move from ticket spinlocks to the MCS-based qspinlock, whose
waiters spin on private locations~\cite{corbet2014qspinlock}.  \bigqueuegate{}
is a version of \ticketgate{} in which each waiter spins on two locations: its
own {\em pool word} and \code{skip\_to}.  The pool word plays the role of the
private node a qspinlock waiter spins on: a word in a shared pool, associated
with the waiter's ticket, that the releaser writes when the ticket's turn
comes, granting the waiter the lock.  Spinning on the word is cheap because it
is private.  Spinning on \code{skip\_to} lets the waiter see an abort in
constant time, and it is cheap too: unlike \code{serving}, \code{skip\_to} is
only updated on an abort.

\paragraph{Design.}
A waiter that holds a ticket spins on the ticket's pool word.  Analogous to a
queue lock, a releaser passes the lock to the next waiter by writing to the
next ticket's word.  An aborted waiter sees \code{skip\_to} pass its ticket and
frees its word itself; nobody writes to it.  The pool is finite while tickets
are unlimited, so two acquisitions can map to the same word. A word is claimed
with one compare-and-swap, which changes its state from {\em free} to {\em
published}; the previous lock holder changes it to {\em granted} when passing
the lock.  A word can change hands in the middle of a handover, when an abort
frees it and a later acquisition claims it.  In that case, the previous
holder's compare-and-swap fails, rather than waking the wrong waiter, because
the word holds the ticket and bucket of the acquisition that claimed it.

The pool must make two kinds of conflicts rare while using a reasonable amount
of memory. When two acquisitions map to the same pool word, the later one falls
back to spinning on \code{serving} and pays \ticketgate{}'s costs. When the
words of two waiters share a cache line, a write to either word invalidates the
line in the cache of the waiter spinning on the other: this false sharing is
costly. Consider first a pool with as many cache lines as the table has hash
buckets: $E$ lines, where Linux sizes $E$ at four buckets per thread, rounded
up to a power of two, so $E \geq 4\ncpu$ at one thread per CPU.  We assign the
word of ticket $t$ of bucket $b$ to line $(t + b) \bmod E$; within the line,
which holds eight 64-bit words, the word is number $b \bmod 8$. Consecutive
tickets of a bucket thus fall in consecutive lines, so the waiters of one
barrier instance never conflict.  Distinct buckets rarely conflict either: a
thread holds a word only while it waits in the queue for the lock, during which
preemption is disabled (\autoref{sec:impl}), so at most $\ncpu$ words are live
over the $E$ lines, and two buckets conflict only if their live words land on
the same line at the same time. Such a conflict is also short-lived: the words
involved are freed when their waiters are served or aborted, and since every
ticket a bucket takes moves its words one line forward, the two buckets meet
again only if they keep taking tickets at the same pace. Finally, to make both
conflicts rarer, a budget $\rho$ enlarges the pool to $\rho E$ lines, $E$ rows
of $\rho$ lines each; $\rho$ defaults to four.  Ticket $t$ of bucket $b$ then
takes row $(t + b) \bmod E$ and, within the row, line $b \bmod \rho$, so two
buckets that meet in a row conflict only if their numbers are equal modulo
$\rho$.

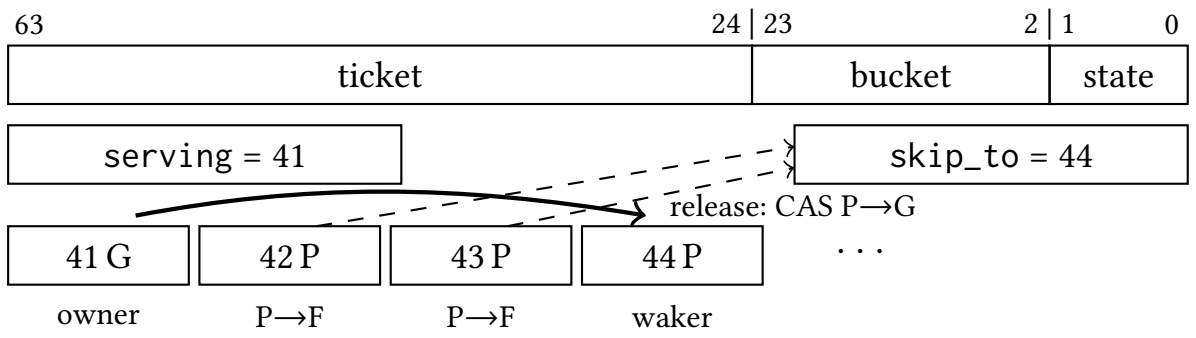
\begin{figure}[t]
\centering
\begin{tikzpicture}[x=1pt,y=1pt,font=\scriptsize]
\draw (0,34) rectangle (140,45) node[midway,yshift=-0.7pt] {\strut ticket};
\draw (140,34) rectangle (196,45) node[midway,yshift=-0.7pt] {\strut bucket};
\draw (196,34) rectangle (222,45) node[midway,yshift=-0.7pt] {\strut state};
\node[font=\tiny] at (4,49) {63};
\node[font=\tiny] at (140,49) {24\,$|$\,23};
\node[font=\tiny] at (196,49) {2\,$|$\,1};
\node[font=\tiny] at (219,49) {0};
\draw (0,19) rectangle (74,30) node[midway,yshift=-0.7pt] {\strut\code{serving} = 41};
\draw (148,19) rectangle (222,30) node[midway,yshift=-0.7pt] {\strut\code{skip\_to} = 44};
\foreach \i/\l in {0/{41\,G},1/{42\,P},2/{43\,P},3/{44\,P}}{
  \draw (\i*36,0) rectangle (\i*36+34,11);
  \node[yshift=-0.7pt] at (\i*36+17,5.5) {\strut\l};
}
\node at (4*36+17,5.5) {$\cdots$};
\node[font=\tiny] at (17,-6) {owner};
\node[font=\tiny] at (36+17,-6) {P$\to$F};
\node[font=\tiny] at (2*36+17,-6) {P$\to$F};
\node[font=\tiny] at (3*36+17,-6) {waker};
\draw[->,thick] (24,13) .. controls (56,19) and (84,19) .. (3*36+12,13);
\node[anchor=west,font=\tiny] at (121,15) {release: CAS P$\to$G};
\draw[->,dashed] (36+22,11) -- (148,26);
\draw[->,dashed] (2*36+22,11) -- (148,22);
\end{tikzpicture}
\caption{Pool words during a release with a pending abort; ``F'', ``P'', and
``G'' are the free, published, and granted states.}
\label{fig:sqring}
\end{figure}

\autoref{fig:sqring} shows a release with a pending abort.  Tickets 42 to 44
are queued, and the wake-all holds ticket 44, published in \code{skip\_to}. The
releaser of ticket 41 publishes \code{serving} = 44 and grants pool word 44
with one compare-and-swap, taking the word from published to granted
(``P$\to$G'' in the figure).  The aborted waiters 42 and 43 see \code{skip\_to}
pass their tickets (dashed arrows) and free their own words (``P$\to$F''); the
release never touches their words.

\subsection{Parallelizing wake-ups}
\label{sec:parallel}
\label{sec:detach}

Parallel wake-ups address the case where many waiters obtain the bucket lock
and sleep, illustrated, in the extreme, by the second microbenchmark
(\autoref{fig:barrier2}).  On this microbenchmark, where all waiters sleep,
parallel wake-ups make \sys up to 8.7$\times$ faster than mainline when using
all hardware threads.

\paragraph{Design.}
Sleeping waiters do not contend with the waker for the bucket lock, and thus
they do not contribute to the cost 1 of \autoref{sec:wakecost}.  Accordingly,
we turn our attention to costs 2 and 3, which relate to waiter collection and
wake-ups.  To address these costs, \sys moves work from the waker, in the
critical path, to the waiters, either before they sleep or after they wake up.
In both cases, the waiters' added work is done in parallel, and is done mostly
outside of the critical path.

For the collection step, the linear scan is induced by the fact that a single
bucket of the hash table may contain waiters for multiple futexes. Furthermore,
the waker can provide a bitset, further restricting the set of threads to wake,
implying the need to check the bitset of each waiter for compatibility.  The
linear scan is unnecessary, however, if the bucket is known to contain only
threads waiting for the same futex, i.e., having the same key, and
providing the same bitset.  To track this case, we extend the bucket with a
flag, indicating whether the set of waiters is empty ({\tt HB\_ZERO}), contains
only waiters having the same key and bitset ({\tt HB\_ALLSAME}), or contains
waiters that may have different keys or bitsets ({\tt HB\_DIFFERENT}).  When
all waiters have the same key and bitset, the bucket also records the key and
bitset values.  The wait path updates this flag for each incoming waiter,
according to the waiter's key and bitset.  This represents a small overhead for
the waiter, but is outside the critical path.

For the wake-up step, the key idea is to distribute the set of waking threads
to other threads, who can then perform the wake-up in parallel.  These {\em
delegate wakers} must execute futex code, into which we can interject wake
operations.  We use the threads that a waker wakes as delegate wakers, since
the waker interacts directly with these threads, and thus can pass to them the
required information.  This strategy furthermore makes it possible to limit the
number of delegate wakers to the number that is needed to wake the number of
sleeping threads, and thus limit the amount of overhead the delegate wakers
incur.

A wake-up only designates delegate wakers when the waker wants to wake multiple
threads, all of the sleeping threads have the same key and bitset ({\tt
HB\_ALLSAME}), and all of the sleeping threads should be woken.  If any of
these constraints is not met, the waker falls back to the mainline's
implementation.  If the key or bitset of the waker is not compatible with the
information recorded in the bucket, the waker returns immediately; there are no
threads to wake and no scan of threads is needed. Otherwise, the waker detaches
the complete set of waiters from the bucket and passes them to a wake-up
function (\autoref{lst:parwake}).  This wake-up function not only wakes up
threads from the set, it also passes the set to the woken threads
(\autoref{lst:parwake}, line \ref{li:recruit}), so that they can also wake
threads from the set.  Other waits can proceed on the same bucket during these
wakes with no interference.

\begin{lstlisting}[float=tp, style=diff, caption={The wake-up function,
\code{futex\_wake\_up\_loop()}.}, label={lst:parwake}]
void futex_wake_up_loop(struct front *front) {
	int i, batch = WAKE_BATCH, top = front->ctr;
	while ((i=atomic_fetch_add(batch,&front->cur))<top) {(*@\label{li:atomop}@*)
		int end = min(i + batch, top);
		for ( ; i < end; i++) {
			struct futex_q *q = front->arr[i];
			if (i * batch < top) { /* recruit */
				q->towake = front; (*@\label{li:recruit}@*)
				atomic_inc(&front->refcount); (*@\label{li:delinc}@*)
			}
			futex_wake_up(q);
		}
	}
	if (!atomic_dec_return(&front->refcount))
		kfree(front); (*@\label{li:arrayfree}@*)
}
\end{lstlisting}

\paragraph{Wake-up function.}
\looseness-1
To present the waking function in more detail, we first consider the
representation of the set of waiters.  The original mainline implementation
represents the set of waiters as a doubly linked list.  This representation
allows constant-time insertion when a waiter arrives, constant-time deletion
when a waiter is chosen to be woken up, and can accommodate an unbounded number
of sleeping waiters.  Such a data structure, however, is not suitable for
concurrent access by the delegate wakers.  In particular, in order to minimize
overhead we do not want to reintroduce linearization by making the delegate
wakers take another lock.  At the same time, we do not want to lose the
benefits of lists for the cases where the use of delegate wakers is not
possible.

To address these issues, we introduce a second representation of the set of
sleeping threads, as an array, used only in the {\tt HB\_ALLSAME} state. The
array has as many elements as the number of CPUs, to accommodate the common
case of one thread per CPU (as in, e.g., default OpenMP barriers). More waiters
than the number of CPUs causes the flag to be reset to {\tt HB\_DIFFERENT},
abandoning the optimization.  On a wait, a waiter takes the first empty element
in the array, as indicated by a counter stored in the array, and sets this
element to point to the waiter's entry in the list.  On a wake in the {\tt
HB\_ALLSAME} state, with compatible key and bitset, the waker simply detaches
the array and the list from the bucket, while holding the bucket lock. The
waker then releases the bucket lock and passes the array to the waking
function.  In this function, both the waker and the delegate wakers, once they
are identified, iterate over the array using a shared index that is checked and
updated locklessly, using atomic operations (\autoref{lst:parwake}, line
\ref{li:atomop}). At each step a waker or delegate waker claims a {\em chunk}
of $N$ sleeping threads (we evaluate the impact of the value of $N$ in
\autoref{sec:parameters}).  On each wake, until all sleeping threads have been
accounted for, the waker passes the array and shared index to the waking thread
(\autoref{lst:parwake}, line \ref{li:recruit}), which, after its wake-up,
becomes a delegate waker.  The array is managed by a reference count,
incremented for each delegate waker (\autoref{lst:parwake}, line
\ref{li:delinc}).  When a waker sees the shared index reach the end of the
array, it decrements the reference count. When a waker decrements the reference
count to zero, it frees the array (\autoref{lst:parwake}, line
\ref{li:arrayfree}).

This approach requires allocating the array in which to hold the waiters. Even
if this is done by a waiter, and is thus not in the critical path, we want to
avoid the cost of the memory management in the common case where a single
thread is waiting for a lock.  Accordingly, we introduce a new flag for the
first waiter, {\tt HB\_ONE}.  The first waiter changes the flag to {\tt
HB\_ONE} and records its key and bitset in the bucket, but only adds itself to
the linked list.  If the next waiter also has the same key and bitset, it sets
the flag to {\tt HB\_ALLSAME}, allocates the array, and initializes the first
element of the array with the first thread and the second element with itself.
The parallel wake is performed in this case.  A wake when the flag is {\tt
HB\_ONE} uses the original mainline implementation.

If a waker does not match the constraints, it falls back to the mainline
implementation.  If during the collection step the waker finds matching threads
but does not wake all waiting threads, then the bucket flag is reset to {\tt
HB\_DIFFERENT}.  If the collection step finds no matching threads, the current
flag still reflects the state of the threads waiting in the bucket, and no
change is made.

\paragraph{Correctness.}
\label{sec:correctness}

The delegate wakers iterate over the detached array without holding the bucket
lock, departing from the lifetime rule of \autoref{sec:futexes}. Two races
follow.  First, a thread may be woken by both a delegate waker, and,
e.g., a concurrent wake on another futex the thread has been requeued to.
Each wake claims the thread with the same compare-and-swap, on the same
per-thread field, as mainline's deferred wake-up lists, so a thread is woken at
most once even when one of the wakes runs the unmodified path. Second, a waiter
woken by a timeout or a signal, rather than by a futex wake, must remove its
record from the bucket's list, and a wake-all may have detached the list in the
meantime.  To detect this, each bucket maintains a {\em wake epoch},
incremented at every bulk detach, and each waiter records the epoch at enqueue
time; both operations occur under the bucket lock.  Before removing its record,
the waiter takes the bucket lock and compares its recorded epoch to the
bucket's.  If they are equal, no detach has happened since the waiter enqueued:
its record is still in the bucket's list, and the waiter unlinks it as in
mainline.  If they differ, a wake-all has moved the record, with the rest of
the list, into a detached array, and the waker or a delegate will wake the
waiter through it, or already has.  Either way, the record lives on the
waiter's stack, so the waiter must not return while a waker can still reach the
record: the waiter sleeps, uninterruptibly, until that wake's final access
clears the record's bucket pointer, and then returns to user space as woken, as
a mainline waiter already does when it is woken before it can remove itself.

\section{Implementation}
\label{sec:impl}

We have implemented \sys in Linux 6.19.  The patch adds 1,284 lines of code.
Of these lines, 738 are in the futex subsystem (\code{kernel/futex/}), the two
gates are self-contained headers of 94 (\ticketgate{}) and 334 (\queuegate{})
lines, and the remaining lines mostly concern build options.

A thread stores the ticket of its acquisition in a per-CPU slot; there are two
slots per CPU because a requeue holds two bucket locks at once
(\autoref{sec:futexes}).  Preemption is disabled from the claim of a ticket to
the release of the qspinlock, as mainline does across the bucket lock's
critical section.  An in-flight acquisition thus never leaves its CPU, so two
slots suffice and \queuegate{} has at most one live pool word per CPU
(\autoref{sec:queuegate}).

\bigsys's wait loops use \code{smp\_cond\_\allowbreak load\_\allowbreak
acquire()}.  On x86, the loop spins, reevaluating its condition at every
iteration.  On ARM, it halts the core with the \code{WFE} (wait for event)
instruction; the core reevaluates only when an event arrives, such as a write
to the monitored cache line.  \bigticketgate{}'s aborts are writes to
\code{serving}, the line its waiters monitor.  \bigqueuegate{}'s waiters
monitor their private pool words, so after an abort writes \code{skip\_to}, the
waker executes an \code{SEV} (send event) instruction, waking every parked
core.

While evaluating \sys, we found an allocation storm in mainline's private-table
resizing: when a resize is in flight, every thread creation allocates and frees
a full-size table.  We wrote a fix; every kernel we evaluate includes it, and
we will send it to the futex maintainers. Only \queuegate{} was noticeably
affected: due to its pool, the storm allocates and frees significantly more
memory.

\section{Evaluation}
\label{sec:eval}

We evaluate \sys with three microbenchmarks and a wide range of applications
that use barriers, on the six machines of \autoref{tab:machines}.  The
evaluation answers six questions: (i)~how much faster does \sys make barriers
(\autoref{sec:micro}), and do the gains carry over to applications
(\autoref{sec:nas}, \autoref{sec:apps})?  (ii)~how does \ticketgate{} perform
relative to \queuegate{} (\autoref{sec:micro}, \autoref{sec:hashbucket},
\autoref{sec:nas})? (iii)~do alternative approaches, such as a faster bucket
lock or a user-level tree of wake-ones, achieve the same gains
(\autoref{sec:tclocks}, \autoref{sec:llvm})?  (iv)~how much do the abort gate
and the parallel wake each contribute (\autoref{sec:ablation})?  (v)~does \sys
avoid the performance collapse of user-space spinning when the machine is
oversubscribed (\autoref{sec:oversub})?  And (vi)~how sensitive are the results
to \sys's parameters (\autoref{sec:parameters})?

\paragraph{Methodology}
\label{sec:method}

Our experiments are carried out on Intel, AMD, and ARM servers
(\autoref{tab:machines}). Each microbenchmark measurement is repeated 20 times
(\autoref{sec:micro}, \autoref{sec:hashbucket}, and \autoref{sec:tclocks}); the
measurements of the other experiments are repeated between 3 and 30 times,
depending on the configuration's run time, as detailed in the supplementary
material.  We report medians throughout.  The microbenchmarks report their own
timings. Timings for the other experiments are obtained using
\code{hyperfine}~\cite{hyperfine}.  All experiments pin one thread per hardware
thread.  For the microbenchmarks, placement is balanced across sockets and L3
domains, and all of a core's hardware threads are used before the next core.
All other tested applications use OpenMP, and thus we use {\tt
OMP\_PLACES=threads} and {\tt OMP\_PROC\_BIND=TRUE}.  We use the TEO cpuidle
governor~\cite{teo} on \code{intel-104}\footnote{We have observed that
\code{intel-104} and other tested Intel Ice Lake machines have a very long exit
latency from the lowest idle state, C6.  The mainline developers suggest to use
TEO for such machines.} and the default menu governor on the other machines.
\alttext{The \sys kernels run}{Our approach runs} with a wake batch $N = 4$, a
linger factor $\lambda = 4$, and a pool budget $\rho = 4$ cache lines; the
specific values of these parameters have little impact
(\autoref{sec:parameters}).

\subsection{Barrier microbenchmarks}
\label{sec:micro}

The two barrier benchmarks were presented with \autoref{barrier} and
\autoref{fig:barrier2}.  From two threads to all the hardware threads of each
machine, mainline's time per barrier grows by a factor of 11 to 63 in
\autoref{barrier} and of 33 to 167 in \autoref{fig:barrier2}; \sys brings these
factors down to 4 to 16 and 9 to 22.  The two benchmarks also let us compare
the \ticketgate{} and \queuegate{} gates.  In \autoref{barrier}, where the
threads rarely have time to sleep and the gate itself is the bottleneck, the
outcome varies across machines: \queuegate{} is ahead of \ticketgate{} by 91\%
on \code{amd-256}, by 33\% on \code{arm-80}, and by 27\% on \code{arm-256}, and
the two are within 4\% of each other elsewhere; \autoref{sec:hashbucket}
examines this architecture dependence.  In \autoref{fig:barrier2}, where every
release wakes sleeping threads and the parallel wake dominates the cost, the
choice of gate makes little difference: with all hardware threads in use, the
two gates are within 8\% of each other on every machine.

\subsection{Overhead of the abort gates}
\label{sec:hashbucket}

\begin{figure}[t]
\centering
\includegraphics[width=\columnwidth]{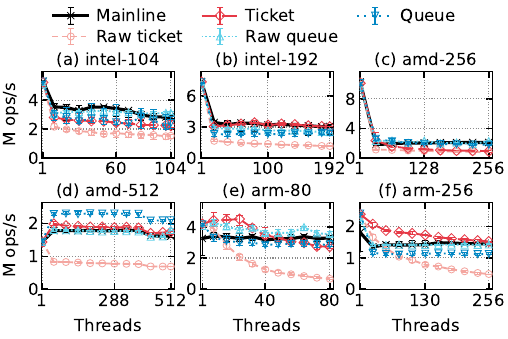}
\caption{Throughput of \code{perf bench futex hash} with every thread on one
bucket, the worst case for an abort gate; higher is better. \code{mainline} is
Linux 6.19.}
\label{fig:futexhash}
\end{figure}

\looseness-1
We evaluate the two gates with \code{perf bench futex hash}, which stresses the
futex hash table; we set it up so that every thread hashes to one bucket,
putting all the load on a single bucket lock.  Each thread repeatedly issues
\code{futex\_wait} calls that fail their check of the futex word and return
without sleeping.  The benchmark issues no wake-alls, so a gate activated on
demand would stay inactive; we therefore build the gate as always active. This
represents a worst case for \sys: the gate's extra complexity buys nothing
without aborts.  \autoref{fig:futexhash} reports throughput on the six
machines; the ``Raw \ticketgate{}'' and ``Raw \queuegate{}'' curves show
each abortable lock used as the bucket lock, without the gate and its trylock
fast path.

\begin{figure*}[p]
\centering
\def\evalcolht{\dimexpr\textheight-2\baselineskip\relax}%
\makebox[\textwidth][s]{%
\begin{minipage}[t][\evalcolht][t]{0.485\textwidth}
\centering
\begin{subfigure}[t][\evalcolht][t]{\linewidth}
\centering
\caption{NAS OpenMP benchmarks, passive wait policy, one pinned thread per CPU.  For each machine and class, the class line gives mainline's median runtime in seconds, and the two lines below it each abort gate's speedup over it, with darker cells for larger speedups.}
\label{tab:nas}
\centering\scriptsize
\renewcommand{\arraystretch}{0.93}
\setlength{\tabcolsep}{1.6pt}
\begin{tabularx}{\linewidth}{@{}cl>{\raggedleft\arraybackslash}X>{\raggedleft\arraybackslash}X>{\raggedleft\arraybackslash}X>{\raggedleft\arraybackslash}X>{\raggedleft\arraybackslash}X>{\raggedleft\arraybackslash}X>{\raggedleft\arraybackslash}X>{\raggedleft\arraybackslash}X>{\raggedleft\arraybackslash}X}
\hline
 & & \code{bt} & \code{cg} & \code{ep} & \code{ft} & \code{is} & \code{lu} & \code{mg} & \code{sp} & \code{ua} \\\hline
\multirow{12}{*}{\rotatebox[origin=c]{90}{\code{intel-104}}} & \textbf{Class A} & 0.96\,s & 0.17\,s & 0.13\,s & 0.11\,s & 0.05\,s & 1.15\,s & 0.21\,s & 0.90\,s & 5.20\,s \\
 & \bigticketgate{} & \cellcolor{nasup!23}1.05$\times$ & \cellcolor{nasup!63}\textcolor{white}{1.85$\times$} & 1.00$\times$ & 1.00$\times$ & \cellcolor{nasdown!12}0.99$\times$ & \cellcolor{nasup!27}1.08$\times$ & \cellcolor{nasup!57}1.62$\times$ & \cellcolor{nasup!49}1.39$\times$ & \cellcolor{nasup!71}\textcolor{white}{2.31$\times$} \\
 & \bigqueuegate{} & \cellcolor{nasup!23}1.05$\times$ & \cellcolor{nasup!63}\textcolor{white}{1.86$\times$} & 1.00$\times$ & \cellcolor{nasup!16}1.02$\times$ & \cellcolor{nasup!12}1.01$\times$ & \cellcolor{nasup!27}1.08$\times$ & \cellcolor{nasup!52}1.47$\times$ & \cellcolor{nasup!49}1.38$\times$ & \cellcolor{nasup!71}\textcolor{white}{2.28$\times$} \\
 & \textbf{Class B} & 4.12\,s & 1.77\,s & 0.47\,s & 0.99\,s & 0.14\,s & 3.68\,s & 0.49\,s & 2.88\,s & 7.25\,s \\
 & \bigticketgate{} & \cellcolor{nasup!12}1.01$\times$ & \cellcolor{nasup!44}1.29$\times$ & 1.00$\times$ & 1.00$\times$ & \cellcolor{nasup!12}1.01$\times$ & \cellcolor{nasup!19}1.03$\times$ & \cellcolor{nasup!48}1.36$\times$ & \cellcolor{nasup!27}1.08$\times$ & \cellcolor{nasup!61}\textcolor{white}{1.75$\times$} \\
 & \bigqueuegate{} & \cellcolor{nasup!12}1.01$\times$ & \cellcolor{nasup!43}1.27$\times$ & 1.00$\times$ & 1.00$\times$ & \cellcolor{nasup!12}1.01$\times$ & \cellcolor{nasup!19}1.03$\times$ & \cellcolor{nasup!47}1.35$\times$ & \cellcolor{nasup!27}1.08$\times$ & \cellcolor{nasup!60}\textcolor{white}{1.73$\times$} \\
 & \textbf{Class C} & 17.95\,s & 4.96\,s & 1.23\,s & 4.41\,s & 0.49\,s & 15.55\,s & 2.75\,s & 17.08\,s & 19.24\,s \\
 & \bigticketgate{} & 1.00$\times$ & \cellcolor{nasup!25}1.06$\times$ & 1.00$\times$ & 1.00$\times$ & 1.00$\times$ & 1.00$\times$ & \cellcolor{nasup!23}1.05$\times$ & \cellcolor{nasup!19}1.03$\times$ & \cellcolor{nasup!36}1.17$\times$ \\
 & \bigqueuegate{} & 1.00$\times$ & \cellcolor{nasup!23}1.05$\times$ & 1.00$\times$ & 1.00$\times$ & 1.00$\times$ & \cellcolor{nasdown!12}0.99$\times$ & \cellcolor{nasup!23}1.05$\times$ & \cellcolor{nasup!19}1.03$\times$ & \cellcolor{nasup!36}1.17$\times$ \\
 & \textbf{Class D} & 382\,s & 154\,s & 18.57\,s & 203\,s & --$^{\dagger}$ & 261\,s & 46.85\,s & 365\,s & 349\,s \\
 & \bigticketgate{} & 1.00$\times$ & 1.00$\times$ & 1.00$\times$ & \cellcolor{nasdown!12}0.99$\times$ & --$^{\dagger}$ & \cellcolor{nasdown!21}0.96$\times$ & \cellcolor{nasup!12}1.01$\times$ & \cellcolor{nasup!16}1.02$\times$ & \cellcolor{nasup!12}1.01$\times$ \\
 & \bigqueuegate{} & 1.00$\times$ & 1.00$\times$ & 1.00$\times$ & 1.00$\times$ & --$^{\dagger}$ & \cellcolor{nasdown!16}0.98$\times$ & \cellcolor{nasup!12}1.01$\times$ & \cellcolor{nasup!12}1.01$\times$ & \cellcolor{nasup!12}1.01$\times$ \\
\hline
\multirow{12}{*}{\rotatebox[origin=c]{90}{\code{intel-192}}} & \textbf{Class A} & 0.84\,s & 0.41\,s & 0.11\,s & 0.06\,s & 0.04\,s & 1.27\,s & 0.22\,s & 1.64\,s & 13.43\,s \\
 & \bigticketgate{} & \cellcolor{nasup!53}1.50$\times$ & \cellcolor{nasup!81}\textcolor{white}{3.15$\times$} & 1.00$\times$ & \cellcolor{nasup!27}1.08$\times$ & \cellcolor{nasup!25}1.06$\times$ & \cellcolor{nasup!47}1.34$\times$ & \cellcolor{nasup!57}1.62$\times$ & \cellcolor{nasup!72}\textcolor{white}{2.38$\times$} & \cellcolor{nasup!83}\textcolor{white}{3.45$\times$} \\
 & \bigqueuegate{} & \cellcolor{nasup!54}1.51$\times$ & \cellcolor{nasup!82}\textcolor{white}{3.25$\times$} & \cellcolor{nasup!12}1.01$\times$ & \cellcolor{nasup!27}1.08$\times$ & \cellcolor{nasup!23}1.05$\times$ & \cellcolor{nasup!47}1.35$\times$ & \cellcolor{nasup!57}1.63$\times$ & \cellcolor{nasup!73}\textcolor{white}{2.44$\times$} & \cellcolor{nasup!83}\textcolor{white}{3.48$\times$} \\
 & \textbf{Class B} & 2.16\,s & 2.09\,s & 0.19\,s & 0.46\,s & 0.07\,s & 2.68\,s & 0.71\,s & 2.74\,s & 14.87\,s \\
 & \bigticketgate{} & \cellcolor{nasup!37}1.18$\times$ & \cellcolor{nasup!74}\textcolor{white}{2.49$\times$} & 1.00$\times$ & \cellcolor{nasup!12}1.01$\times$ & \cellcolor{nasup!16}1.02$\times$ & \cellcolor{nasup!25}1.06$\times$ & \cellcolor{nasup!66}\textcolor{white}{1.98$\times$} & \cellcolor{nasup!54}1.53$\times$ & \cellcolor{nasup!78}\textcolor{white}{2.89$\times$} \\
 & \bigqueuegate{} & \cellcolor{nasup!37}1.18$\times$ & \cellcolor{nasup!74}\textcolor{white}{2.54$\times$} & 1.00$\times$ & 1.00$\times$ & \cellcolor{nasup!12}1.01$\times$ & \cellcolor{nasup!26}1.07$\times$ & \cellcolor{nasup!66}\textcolor{white}{2.01$\times$} & \cellcolor{nasup!55}1.55$\times$ & \cellcolor{nasup!79}\textcolor{white}{2.95$\times$} \\
 & \textbf{Class C} & 8.58\,s & 2.88\,s & 0.51\,s & 1.96\,s & 0.22\,s & 7.49\,s & 2.02\,s & 8.54\,s & 19.27\,s \\
 & \bigticketgate{} & \cellcolor{nasup!16}1.02$\times$ & \cellcolor{nasup!57}1.60$\times$ & 1.00$\times$ & \cellcolor{nasdown!12}0.99$\times$ & 1.00$\times$ & \cellcolor{nasup!12}1.01$\times$ & \cellcolor{nasup!40}1.22$\times$ & \cellcolor{nasup!23}1.05$\times$ & \cellcolor{nasup!69}\textcolor{white}{2.14$\times$} \\
 & \bigqueuegate{} & \cellcolor{nasup!16}1.02$\times$ & \cellcolor{nasup!57}1.62$\times$ & 1.00$\times$ & 1.00$\times$ & 1.00$\times$ & \cellcolor{nasup!12}1.01$\times$ & \cellcolor{nasup!40}1.22$\times$ & \cellcolor{nasup!23}1.05$\times$ & \cellcolor{nasup!70}\textcolor{white}{2.22$\times$} \\
 & \textbf{Class D} & 182\,s & 76.35\,s & 7.09\,s & 56.63\,s & --$^{\dagger}$ & 129\,s & 25.69\,s & 203\,s & 176\,s \\
 & \bigticketgate{} & 1.00$\times$ & \cellcolor{nasup!12}1.01$\times$ & 1.00$\times$ & 1.00$\times$ & --$^{\dagger}$ & 1.00$\times$ & \cellcolor{nasup!21}1.04$\times$ & 1.00$\times$ & \cellcolor{nasup!25}1.06$\times$ \\
 & \bigqueuegate{} & 1.00$\times$ & \cellcolor{nasup!12}1.01$\times$ & 1.00$\times$ & 1.00$\times$ & --$^{\dagger}$ & 1.00$\times$ & \cellcolor{nasup!21}1.04$\times$ & 1.00$\times$ & \cellcolor{nasup!25}1.06$\times$ \\
\hline
\multirow{12}{*}{\rotatebox[origin=c]{90}{\code{amd-256}}} & \textbf{Class A} & 0.64\,s & 0.37\,s & 0.09\,s & 0.06\,s & 0.04\,s & 1.13\,s & 0.20\,s & 1.52\,s & 14.23\,s \\
 & \bigticketgate{} & \cellcolor{nasup!62}\textcolor{white}{1.80$\times$} & \cellcolor{nasup!69}\textcolor{white}{2.15$\times$} & \cellcolor{nasdown!12}0.99$\times$ & \cellcolor{nasup!31}1.11$\times$ & \cellcolor{nasup!35}1.15$\times$ & \cellcolor{nasup!56}1.59$\times$ & \cellcolor{nasup!62}\textcolor{white}{1.81$\times$} & \cellcolor{nasup!80}\textcolor{white}{3.04$\times$} & \cellcolor{nasup!89}\textcolor{white}{4.23$\times$} \\
 & \bigqueuegate{} & \cellcolor{nasup!61}\textcolor{white}{1.75$\times$} & \cellcolor{nasup!80}\textcolor{white}{3.07$\times$} & \cellcolor{nasdown!19}0.97$\times$ & \cellcolor{nasup!32}1.12$\times$ & \cellcolor{nasup!35}1.15$\times$ & \cellcolor{nasup!57}1.62$\times$ & \cellcolor{nasup!68}\textcolor{white}{2.13$\times$} & \cellcolor{nasup!81}\textcolor{white}{3.21$\times$} & \cellcolor{nasup!90}\textcolor{white}{4.43$\times$} \\
 & \textbf{Class B} & 1.37\,s & 2.49\,s & 0.20\,s & 0.34\,s & 0.07\,s & 2.19\,s & 0.66\,s & 1.97\,s & 15.38\,s \\
 & \bigticketgate{} & \cellcolor{nasup!42}1.25$\times$ & \cellcolor{nasup!79}\textcolor{white}{2.98$\times$} & \cellcolor{nasdown!12}0.99$\times$ & \cellcolor{nasup!21}1.04$\times$ & \cellcolor{nasup!27}1.08$\times$ & \cellcolor{nasup!41}1.24$\times$ & \cellcolor{nasup!77}\textcolor{white}{2.80$\times$} & \cellcolor{nasup!66}\textcolor{white}{2.02$\times$} & \cellcolor{nasup!87}\textcolor{white}{3.95$\times$} \\
 & \bigqueuegate{} & \cellcolor{nasup!42}1.25$\times$ & \cellcolor{nasup!86}\textcolor{white}{3.87$\times$} & \cellcolor{nasdown!16}0.98$\times$ & \cellcolor{nasup!23}1.05$\times$ & \cellcolor{nasup!26}1.07$\times$ & \cellcolor{nasup!40}1.22$\times$ & \cellcolor{nasup!80}\textcolor{white}{3.12$\times$} & \cellcolor{nasup!66}\textcolor{white}{1.99$\times$} & \cellcolor{nasup!87}\textcolor{white}{4.00$\times$} \\
 & \textbf{Class C} & 4.28\,s & 2.94\,s & 0.35\,s & 1.07\,s & 0.18\,s & 5.92\,s & 1.22\,s & 4.58\,s & 18.06\,s \\
 & \bigticketgate{} & \cellcolor{nasup!33}1.13$\times$ & \cellcolor{nasup!73}\textcolor{white}{2.41$\times$} & \cellcolor{nasdown!12}0.99$\times$ & 1.00$\times$ & \cellcolor{nasup!19}1.03$\times$ & \cellcolor{nasup!27}1.08$\times$ & \cellcolor{nasup!60}\textcolor{white}{1.72$\times$} & \cellcolor{nasup!46}1.33$\times$ & \cellcolor{nasup!80}\textcolor{white}{3.09$\times$} \\
 & \bigqueuegate{} & \cellcolor{nasup!29}1.09$\times$ & \cellcolor{nasup!77}\textcolor{white}{2.74$\times$} & \cellcolor{nasdown!12}0.99$\times$ & 1.00$\times$ & \cellcolor{nasup!19}1.03$\times$ & \cellcolor{nasup!30}1.10$\times$ & \cellcolor{nasup!61}\textcolor{white}{1.76$\times$} & \cellcolor{nasup!46}1.32$\times$ & \cellcolor{nasup!80}\textcolor{white}{3.10$\times$} \\
 & \textbf{Class D} & 80.85\,s & 30.59\,s & 4.45\,s & 26.41\,s & --$^{\dagger}$ & 72.37\,s & 12.76\,s & 87.92\,s & 98.47\,s \\
 & \bigticketgate{} & \cellcolor{nasdown!16}0.98$\times$ & \cellcolor{nasup!25}1.06$\times$ & \cellcolor{nasdown!12}0.99$\times$ & 1.00$\times$ & --$^{\dagger}$ & \cellcolor{nasdown!12}0.99$\times$ & \cellcolor{nasup!33}1.13$\times$ & \cellcolor{nasup!12}1.01$\times$ & \cellcolor{nasup!32}1.12$\times$ \\
 & \bigqueuegate{} & \cellcolor{nasdown!16}0.98$\times$ & \cellcolor{nasup!25}1.06$\times$ & 1.00$\times$ & \cellcolor{nasdown!12}0.99$\times$ & --$^{\dagger}$ & 1.00$\times$ & \cellcolor{nasup!33}1.13$\times$ & \cellcolor{nasup!12}1.01$\times$ & \cellcolor{nasup!32}1.12$\times$ \\
\hline
\multirow{12}{*}{\rotatebox[origin=c]{90}{\code{amd-512}}} & \textbf{Class A} & 1.18\,s & 0.78\,s & 0.36\,s & 0.12\,s & 0.11\,s & 2.13\,s & 0.55\,s & 3.16\,s & 29.60\,s \\
 & \bigticketgate{} & \cellcolor{nasup!69}\textcolor{white}{2.18$\times$} & \cellcolor{nasup!72}\textcolor{white}{2.35$\times$} & 1.00$\times$ & \cellcolor{nasup!30}1.10$\times$ & \cellcolor{nasup!36}1.16$\times$ & \cellcolor{nasup!55}1.55$\times$ & \cellcolor{nasup!51}1.43$\times$ & \cellcolor{nasup!81}\textcolor{white}{3.15$\times$} & \cellcolor{nasup!79}\textcolor{white}{2.98$\times$} \\
 & \bigqueuegate{} & \cellcolor{nasup!68}\textcolor{white}{2.12$\times$} & \cellcolor{nasup!76}\textcolor{white}{2.64$\times$} & \cellcolor{nasdown!16}0.98$\times$ & \cellcolor{nasup!32}1.12$\times$ & \cellcolor{nasup!34}1.14$\times$ & \cellcolor{nasup!55}1.56$\times$ & \cellcolor{nasup!50}1.41$\times$ & \cellcolor{nasup!81}\textcolor{white}{3.15$\times$} & \cellcolor{nasup!85}\textcolor{white}{3.71$\times$} \\
 & \textbf{Class B} & 1.83\,s & 4.43\,s & 0.42\,s & 0.58\,s & 0.14\,s & 3.89\,s & 1.47\,s & 3.74\,s & 31.76\,s \\
 & \bigticketgate{} & \cellcolor{nasup!52}1.47$\times$ & \cellcolor{nasup!78}\textcolor{white}{2.90$\times$} & 1.00$\times$ & \cellcolor{nasup!21}1.04$\times$ & \cellcolor{nasup!27}1.08$\times$ & \cellcolor{nasup!41}1.23$\times$ & \cellcolor{nasup!70}\textcolor{white}{2.25$\times$} & \cellcolor{nasup!70}\textcolor{white}{2.21$\times$} & \cellcolor{nasup!85}\textcolor{white}{3.70$\times$} \\
 & \bigqueuegate{} & \cellcolor{nasup!50}1.41$\times$ & \cellcolor{nasup!81}\textcolor{white}{3.21$\times$} & \cellcolor{nasdown!16}0.98$\times$ & \cellcolor{nasup!23}1.05$\times$ & \cellcolor{nasup!30}1.10$\times$ & \cellcolor{nasup!41}1.24$\times$ & \cellcolor{nasup!71}\textcolor{white}{2.28$\times$} & \cellcolor{nasup!68}\textcolor{white}{2.12$\times$} & \cellcolor{nasup!84}\textcolor{white}{3.55$\times$} \\
 & \textbf{Class C} & 4.93\,s & 5.12\,s & 0.67\,s & 1.71\,s & 0.29\,s & 10.19\,s & 2.49\,s & 7.17\,s & 35.29\,s \\
 & \bigticketgate{} & \cellcolor{nasup!32}1.12$\times$ & \cellcolor{nasup!75}\textcolor{white}{2.58$\times$} & 1.00$\times$ & \cellcolor{nasup!12}1.01$\times$ & \cellcolor{nasup!23}1.05$\times$ & \cellcolor{nasup!25}1.06$\times$ & \cellcolor{nasup!57}1.63$\times$ & \cellcolor{nasup!50}1.41$\times$ & \cellcolor{nasup!84}\textcolor{white}{3.49$\times$} \\
 & \bigqueuegate{} & \cellcolor{nasup!33}1.13$\times$ & \cellcolor{nasup!76}\textcolor{white}{2.65$\times$} & \cellcolor{nasdown!12}0.99$\times$ & \cellcolor{nasup!16}1.02$\times$ & \cellcolor{nasup!19}1.03$\times$ & \cellcolor{nasup!25}1.06$\times$ & \cellcolor{nasup!58}1.64$\times$ & \cellcolor{nasup!49}1.38$\times$ & \cellcolor{nasup!83}\textcolor{white}{3.37$\times$} \\
 & \textbf{Class D} & 91.13\,s & 63.72\,s & 3.70\,s & 57.08\,s & --$^{\dagger}$ & 88.04\,s & 22.70\,s & 160\,s & 166\,s \\
 & \bigticketgate{} & 1.00$\times$ & \cellcolor{nasup!25}1.06$\times$ & 1.00$\times$ & 1.00$\times$ & --$^{\dagger}$ & \cellcolor{nasup!12}1.01$\times$ & \cellcolor{nasup!36}1.16$\times$ & \cellcolor{nasup!25}1.06$\times$ & \cellcolor{nasup!41}1.23$\times$ \\
 & \bigqueuegate{} & \cellcolor{nasup!12}1.01$\times$ & \cellcolor{nasup!21}1.04$\times$ & 1.00$\times$ & 1.00$\times$ & --$^{\dagger}$ & \cellcolor{nasup!12}1.01$\times$ & \cellcolor{nasup!35}1.15$\times$ & \cellcolor{nasup!23}1.05$\times$ & \cellcolor{nasup!41}1.23$\times$ \\
\hline
\multirow{12}{*}{\rotatebox[origin=c]{90}{\code{arm-80}}} & \textbf{Class A} & 0.68\,s & 0.14\,s & 0.10\,s & 0.11\,s & 0.04\,s & 0.97\,s & 0.19\,s & 0.84\,s & 4.07\,s \\
 & \bigticketgate{} & \cellcolor{nasup!35}1.15$\times$ & \cellcolor{nasup!50}1.42$\times$ & 1.00$\times$ & \cellcolor{nasup!16}1.02$\times$ & \cellcolor{nasup!21}1.04$\times$ & \cellcolor{nasup!27}1.08$\times$ & \cellcolor{nasup!36}1.16$\times$ & \cellcolor{nasup!58}1.66$\times$ & \cellcolor{nasup!72}\textcolor{white}{2.38$\times$} \\
 & \bigqueuegate{} & \cellcolor{nasup!35}1.15$\times$ & \cellcolor{nasup!62}\textcolor{white}{1.79$\times$} & 1.00$\times$ & \cellcolor{nasup!16}1.02$\times$ & \cellcolor{nasup!21}1.04$\times$ & \cellcolor{nasup!27}1.08$\times$ & \cellcolor{nasup!36}1.16$\times$ & \cellcolor{nasup!57}1.63$\times$ & \cellcolor{nasup!73}\textcolor{white}{2.42$\times$} \\
 & \textbf{Class B} & 3.17\,s & 2.35\,s & 0.30\,s & 1.10\,s & 0.11\,s & 3.14\,s & 0.58\,s & 3.66\,s & 6.68\,s \\
 & \bigticketgate{} & \cellcolor{nasup!16}1.02$\times$ & \cellcolor{nasup!37}1.18$\times$ & 1.00$\times$ & \cellcolor{nasup!12}1.01$\times$ & 1.00$\times$ & \cellcolor{nasup!19}1.03$\times$ & \cellcolor{nasup!40}1.22$\times$ & \cellcolor{nasup!27}1.08$\times$ & \cellcolor{nasup!62}\textcolor{white}{1.82$\times$} \\
 & \bigqueuegate{} & \cellcolor{nasup!16}1.02$\times$ & \cellcolor{nasup!36}1.17$\times$ & 1.00$\times$ & \cellcolor{nasup!12}1.01$\times$ & \cellcolor{nasup!12}1.01$\times$ & \cellcolor{nasup!19}1.03$\times$ & \cellcolor{nasup!41}1.23$\times$ & \cellcolor{nasup!27}1.08$\times$ & \cellcolor{nasup!62}\textcolor{white}{1.82$\times$} \\
 & \textbf{Class C} & 14.00\,s & 6.24\,s & 1.08\,s & 5.85\,s & 0.40\,s & 12.17\,s & 3.59\,s & 20.67\,s & 21.74\,s \\
 & \bigticketgate{} & \cellcolor{nasup!12}1.01$\times$ & \cellcolor{nasup!25}1.06$\times$ & 1.00$\times$ & 1.00$\times$ & 1.00$\times$ & 1.00$\times$ & \cellcolor{nasup!19}1.03$\times$ & \cellcolor{nasup!12}1.01$\times$ & \cellcolor{nasup!35}1.15$\times$ \\
 & \bigqueuegate{} & \cellcolor{nasup!12}1.01$\times$ & \cellcolor{nasup!25}1.06$\times$ & 1.00$\times$ & 1.00$\times$ & 1.00$\times$ & 1.00$\times$ & \cellcolor{nasup!21}1.04$\times$ & \cellcolor{nasup!12}1.01$\times$ & \cellcolor{nasup!35}1.15$\times$ \\
 & \textbf{Class D} & 321\,s & 511\,s & 16.62\,s & 280\,s & --$^{\dagger}$ & 227\,s & 64.91\,s & 484\,s & 416\,s \\
 & \bigticketgate{} & 1.00$\times$ & 1.00$\times$ & 1.00$\times$ & \cellcolor{nasup!12}1.01$\times$ & --$^{\dagger}$ & 1.00$\times$ & 1.00$\times$ & 1.00$\times$ & \cellcolor{nasup!12}1.01$\times$ \\
 & \bigqueuegate{} & 1.00$\times$ & 1.00$\times$ & 1.00$\times$ & \cellcolor{nasup!16}1.02$\times$ & --$^{\dagger}$ & 1.00$\times$ & 1.00$\times$ & 1.00$\times$ & \cellcolor{nasup!12}1.01$\times$ \\
\hline
\multirow{12}{*}{\rotatebox[origin=c]{90}{\code{arm-256}}} & \textbf{Class A} & 1.83\,s & 0.77\,s & 0.41\,s & 0.27\,s & 0.11\,s & 2.44\,s & 0.42\,s & 3.09\,s & 23.61\,s \\
 & \bigticketgate{} & \cellcolor{nasup!46}1.33$\times$ & \cellcolor{nasup!55}1.56$\times$ & \cellcolor{nasup!12}1.01$\times$ & \cellcolor{nasup!23}1.05$\times$ & \cellcolor{nasup!21}1.04$\times$ & \cellcolor{nasup!43}1.26$\times$ & \cellcolor{nasup!55}1.54$\times$ & \cellcolor{nasup!70}\textcolor{white}{2.22$\times$} & \cellcolor{nasup!77}\textcolor{white}{2.80$\times$} \\
 & \bigqueuegate{} & \cellcolor{nasup!49}1.38$\times$ & \cellcolor{nasup!60}\textcolor{white}{1.73$\times$} & 1.00$\times$ & \cellcolor{nasup!25}1.06$\times$ & \cellcolor{nasup!27}1.08$\times$ & \cellcolor{nasup!48}1.36$\times$ & \cellcolor{nasup!59}1.68$\times$ & \cellcolor{nasup!75}\textcolor{white}{2.60$\times$} & \cellcolor{nasup!84}\textcolor{white}{3.61$\times$} \\
 & \textbf{Class B} & 6.29\,s & 9.10\,s & 1.02\,s & 2.55\,s & 0.19\,s & 6.97\,s & 1.34\,s & 6.29\,s & 26.88\,s \\
 & \bigticketgate{} & \cellcolor{nasup!26}1.07$\times$ & \cellcolor{nasup!42}1.25$\times$ & 1.00$\times$ & \cellcolor{nasup!16}1.02$\times$ & \cellcolor{nasup!16}1.02$\times$ & \cellcolor{nasup!25}1.06$\times$ & \cellcolor{nasup!67}\textcolor{white}{2.08$\times$} & \cellcolor{nasup!44}1.28$\times$ & \cellcolor{nasup!73}\textcolor{white}{2.43$\times$} \\
 & \bigqueuegate{} & \cellcolor{nasup!27}1.08$\times$ & \cellcolor{nasup!44}1.28$\times$ & 1.00$\times$ & \cellcolor{nasup!16}1.02$\times$ & \cellcolor{nasup!19}1.03$\times$ & \cellcolor{nasup!29}1.09$\times$ & \cellcolor{nasup!72}\textcolor{white}{2.36$\times$} & \cellcolor{nasup!47}1.35$\times$ & \cellcolor{nasup!79}\textcolor{white}{2.94$\times$} \\
 & \textbf{Class C} & 24.48\,s & 23.83\,s & 2.54\,s & 12.73\,s & 0.57\,s & 27.42\,s & 3.64\,s & 23.66\,s & 40.57\,s \\
 & \bigticketgate{} & \cellcolor{nasup!12}1.01$\times$ & \cellcolor{nasup!38}1.19$\times$ & 1.00$\times$ & 1.00$\times$ & \cellcolor{nasup!12}1.01$\times$ & \cellcolor{nasup!26}1.07$\times$ & \cellcolor{nasup!44}1.29$\times$ & \cellcolor{nasup!25}1.06$\times$ & \cellcolor{nasup!58}1.65$\times$ \\
 & \bigqueuegate{} & \cellcolor{nasup!16}1.02$\times$ & \cellcolor{nasup!36}1.17$\times$ & 1.00$\times$ & 1.00$\times$ & \cellcolor{nasup!12}1.01$\times$ & \cellcolor{nasup!21}1.04$\times$ & \cellcolor{nasup!46}1.32$\times$ & \cellcolor{nasup!26}1.07$\times$ & \cellcolor{nasup!62}\textcolor{white}{1.81$\times$} \\
 & \textbf{Class D} & 817\,s & 431\,s & 24.85\,s & 445\,s & --$^{\dagger}$ & 580\,s & 57.81\,s & 564\,s & 353\,s \\
 & \bigticketgate{} & \cellcolor{nasup!12}1.01$\times$ & \cellcolor{nasup!12}1.01$\times$ & 1.00$\times$ & 1.00$\times$ & --$^{\dagger}$ & \cellcolor{nasup!12}1.01$\times$ & 1.00$\times$ & 1.00$\times$ & \cellcolor{nasup!26}1.07$\times$ \\
 & \bigqueuegate{} & 1.00$\times$ & \cellcolor{nasdown!16}0.98$\times$ & 1.00$\times$ & 1.00$\times$ & --$^{\dagger}$ & 1.00$\times$ & 1.00$\times$ & \cellcolor{nasup!12}1.01$\times$ & \cellcolor{nasup!27}1.08$\times$ \\
\hline
\end{tabularx}
\parbox[t]{\linewidth}{\raggedright\scriptsize $^{\dagger}$Does not compile.}

\end{subfigure}
\end{minipage}\hfill
\begin{minipage}[t][\evalcolht][t]{0.485\textwidth}
\centering
\begin{subfigure}[t]{\linewidth}
\centering
\caption{Machines used in our experiments. ``Name'' is how each machine is
identified in the figures; \mbox{S$\times$C$\times$T} is sockets $\times$ cores
per socket $\times$ threads per core.}
\label{tab:machines}
\footnotesize
\setlength{\tabcolsep}{3pt}
\begin{tabularx}{\linewidth}{|l|>{\raggedright\arraybackslash}X|c|c|c|}
\hline
Name&CPU&Frequency&S$\times$C$\times$T&Date \\\hline
\code{intel-192}&Intel Xeon Platinum 8568Y+&2.30\,GHz&2$\times$48$\times$2&2024\\
\code{intel-104}&Intel Xeon Gold 5320&2.20\,GHz&2$\times$26$\times$2&2023\\
\code{amd-512}&AMD EPYC 9754&2.25\,GHz&2$\times$128$\times$2&2024\\
\code{amd-256}&AMD EPYC 9555&3.20\,GHz&2$\times$64$\times$2&2025\\
\code{arm-80}&Ampere Altra Q80-30&3.00\,GHz&1$\times$80$\times$1&2025\\
\code{arm-256}&ARM ThunderX2 99xx&2.20\,GHz&2$\times$32$\times$4&2019\\\hline
\end{tabularx}
\end{subfigure}

\vfill
\begin{subfigure}[t]{\linewidth}
\centering
\caption{The NAS kernels under LLVM's OpenMP runtime. Each cell is a
geometric-mean speedup over the six barrier-intensive kernels: left, mainline
LLVM over mainline GCC; right, \sys (\queuegate{}, under GCC) over mainline
LLVM.}
\label{tab:llvm}
{\centering\scriptsize
\setlength{\tabcolsep}{3.5pt}%
\begingroup
\def\sttblbody{%
\hline
&\multicolumn{3}{c}{LLVM vs.\ Mainline GCC}&\multicolumn{3}{c}{\bigqueuegate{} (GCC) vs.\ LLVM}\\
Machine&Class A&Class B&Class C&Class A&Class B&Class C\\\hline
\code{intel-104}&\cellcolor{nasdown!39}0.83$\times$&\cellcolor{nasdown!40}0.82$\times$&\cellcolor{nasdown!45}0.77$\times$&\cellcolor{nasup!61}\textcolor{white}{1.75$\times$}&\cellcolor{nasup!53}1.48$\times$&\cellcolor{nasup!48}1.36$\times$\\
\code{intel-192}&\cellcolor{nasup!46}1.33$\times$&\cellcolor{nasup!43}1.27$\times$&\cellcolor{nasup!28}1.09$\times$&\cellcolor{nasup!56}1.59$\times$&\cellcolor{nasup!49}1.39$\times$&\cellcolor{nasup!38}1.19$\times$\\
\code{amd-256}&\cellcolor{nasup!58}1.64$\times$&\cellcolor{nasup!58}1.64$\times$&\cellcolor{nasup!40}1.22$\times$&\cellcolor{nasup!55}1.54$\times$&\cellcolor{nasup!50}1.40$\times$&\cellcolor{nasup!49}1.38$\times$\\
\code{amd-512}&\cellcolor{nasup!62}\textcolor{white}{1.81$\times$}&\cellcolor{nasup!61}\textcolor{white}{1.76$\times$}&\cellcolor{nasup!49}1.40$\times$&\cellcolor{nasup!43}1.26$\times$&\cellcolor{nasup!40}1.21$\times$&\cellcolor{nasup!40}1.22$\times$\\
\code{arm-80}&\cellcolor{nasdown!40}0.82$\times$&\cellcolor{nasdown!42}0.80$\times$&\cellcolor{nasdown!41}0.81$\times$&\cellcolor{nasup!62}\textcolor{white}{1.80$\times$}&\cellcolor{nasup!53}1.50$\times$&\cellcolor{nasup!44}1.28$\times$\\
\code{arm-256}&\cellcolor{nasup!41}1.23$\times$&\cellcolor{nasup!12}1.01$\times$&\cellcolor{nasdown!39}0.83$\times$&\cellcolor{nasup!55}1.57$\times$&\cellcolor{nasup!55}1.54$\times$&\cellcolor{nasup!52}1.46$\times$\\
\hline
}%
\count255=0 %
\loop
\sbox0{\begin{tabular}{@{\hspace{1.5pt}}lcccccc}\sttblbody\end{tabular}}%
\advance\tabcolsep by \dimexpr(\linewidth-\wd0)/13\relax%
\advance\count255 by 1 %
\ifnum\count255<8 %
\repeat%
\begin{tabular}{@{\hspace{1.5pt}}lcccccc}\sttblbody\end{tabular}%
\endgroup
}
\end{subfigure}

\vfill
\begin{subfigure}[t]{\linewidth}
\centering
\caption{Ablation on the NAS kernels, with the \queuegate{} gate: \alttext{full
\sys}{our full approach}, \sys with the abort disabled (``No ab.''), and \sys
with the parallel wake disabled (``No wk.'').  Each cell is the variant's
geometric-mean speedup over mainline on the six barrier-intensive kernels.}
\label{tab:ablation}
{\centering\scriptsize
\setlength{\tabcolsep}{2pt}%
\begingroup
\def\sttblbody{%
\hline
&\multicolumn{3}{c}{Class A}&\multicolumn{3}{c}{Class B}&\multicolumn{3}{c}{Class C}\\
Machine&Full&No ab.&No wk.&Full&No ab.&No wk.&Full&No ab.&No wk.\\\hline
\code{intel-104}&\cellcolor{nasup!52}1.46$\times$&\cellcolor{nasup!46}1.33$\times$&\cellcolor{nasup!22}1.04$\times$&\cellcolor{nasup!40}1.22$\times$&\cellcolor{nasup!36}1.16$\times$&1.01$\times$&\cellcolor{nasup!22}1.05$\times$&\cellcolor{nasup!21}1.04$\times$&1.00$\times$\\
\code{intel-192}&\cellcolor{nasup!68}\textcolor{white}{2.12$\times$}&\cellcolor{nasup!60}1.71$\times$&\cellcolor{nasup!20}1.04$\times$&\cellcolor{nasup!61}\textcolor{white}{1.76$\times$}&\cellcolor{nasup!55}1.54$\times$&\cellcolor{nasup!20}1.03$\times$&\cellcolor{nasup!45}1.30$\times$&\cellcolor{nasup!40}1.23$\times$&\cellcolor{nasup!13}1.01$\times$\\
\code{amd-256}&\cellcolor{nasup!74}\textcolor{white}{2.53$\times$}&\cellcolor{nasup!55}1.56$\times$&\cellcolor{nasdown!13}0.99$\times$&\cellcolor{nasup!71}\textcolor{white}{2.30$\times$}&\cellcolor{nasup!58}1.64$\times$&\cellcolor{nasdown!15}0.98$\times$&\cellcolor{nasup!59}1.69$\times$&\cellcolor{nasup!50}1.42$\times$&0.99$\times$\\
\code{amd-512}&\cellcolor{nasup!71}\textcolor{white}{2.29$\times$}&\cellcolor{nasup!50}1.41$\times$&\cellcolor{nasup!20}1.03$\times$&\cellcolor{nasup!69}\textcolor{white}{2.14$\times$}&\cellcolor{nasup!51}1.43$\times$&\cellcolor{nasup!21}1.04$\times$&\cellcolor{nasup!59}1.70$\times$&\cellcolor{nasup!46}1.32$\times$&\cellcolor{nasup!17}1.02$\times$\\
\code{arm-80}&\cellcolor{nasup!52}1.47$\times$&\cellcolor{nasup!47}1.35$\times$&\cellcolor{nasup!15}1.02$\times$&\cellcolor{nasup!38}1.20$\times$&\cellcolor{nasup!37}1.17$\times$&1.00$\times$&\cellcolor{nasup!21}1.04$\times$&\cellcolor{nasup!20}1.04$\times$&1.00$\times$\\
\code{arm-256}&\cellcolor{nasup!65}\textcolor{white}{1.93$\times$}&\cellcolor{nasup!61}\textcolor{white}{1.76$\times$}&\cellcolor{nasup!12}1.01$\times$&\cellcolor{nasup!55}1.55$\times$&\cellcolor{nasup!52}1.47$\times$&1.00$\times$&\cellcolor{nasup!40}1.21$\times$&\cellcolor{nasup!38}1.19$\times$&1.00$\times$\\
\hline
}%
\count255=0 %
\loop
\sbox0{\begin{tabular}{@{\hspace{1.5pt}}lccccccccc}\sttblbody\end{tabular}}%
\advance\tabcolsep by \dimexpr(\linewidth-\wd0)/19\relax%
\advance\count255 by 1 %
\ifnum\count255<8 %
\repeat%
\begin{tabular}{@{\hspace{1.5pt}}lccccccccc}\sttblbody\end{tabular}%
\endgroup
}
\end{subfigure}

\vfill
\begin{subfigure}[t]{\linewidth}
\centering
\caption{Execution traces of \code{cg.A} barriers under mainline Linux 6.19,
\sys without the parallel wake, \sys without the abort gate, and \alttext{full
\sys.}{our full approach.}}
\label{fig:traces}
\includegraphics[width=\linewidth]{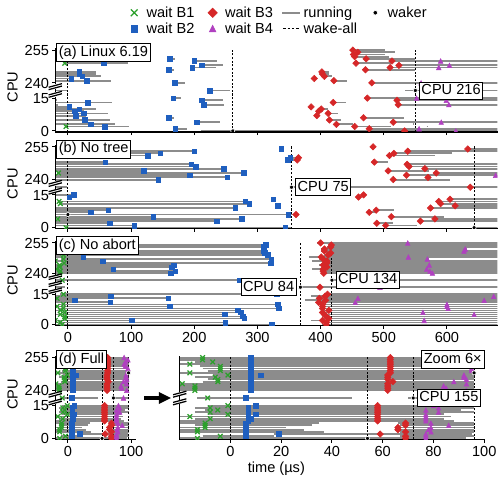}
\end{subfigure}
\end{minipage}}
\caption{Machine specifications, results from the NAS, LLVM, and ablation
experiments, and execution traces of {\ttfamily cg.A}.}
\label{fig:evalpage}
\end{figure*}

Both gates stay close to mainline's throughput.  \bigticketgate{} reaches 0.95
of mainline on geometric mean and 0.82 at full subscription; \queuegate{}
achieves 0.92 and 0.89.  \bigticketgate{} is less steady: its full-subscription
ratio ranges from 0.44 on \code{amd-256} to 1.08 on \code{amd-512}, against
0.78 to 1.30 for \queuegate{}, and it degrades as threads are added, on
\code{amd-256} from 1.31 at 32 threads to 0.44 at 256.  \bigticketgate{}'s
waiters all spin on a single variable (\autoref{sec:queuegate}), which does not
scale, as confirmed by the ``Raw'' curves; the gate hides most of it by
moving the handover off the critical path (\autoref{sec:gates}), and which gate
is faster depends on the machine. Because gates are activated on demand, in
real applications, only the buckets that see wake-alls pay any of the gate's
overhead over mainline's qspinlock, and an application's user mutexes often
will not share a bucket with the few futexes that receive wake-alls, so the
impact on user mutexes is limited.

\subsection{NAS applications}
\label{sec:nas}

\looseness-1
\autoref{tab:nas} reports \sys's speedups on the NAS OpenMP benchmark
kernels~\cite{nas}.  On the six kernels that cross barriers frequently
(\code{bt}, \code{cg}, \code{lu}, \code{mg}, \code{sp}, \code{ua}), \sys is 1.8
to 1.9$\times$ faster than mainline on geometric mean at class A (the smallest
considered input size), depending on the gate, with a maximum of 4.4$\times$
for \code{ua} on \code{amd-256}; \code{ep}, \code{ft}, and \code{is}, which use
fewer barriers, stay within 0.97 and 1.16 of mainline.  The two gates have
similar performance, but \ticketgate{} is slightly slower than \queuegate{} on
the larger machines (256+ CPUs) on the very high barrier frequency benchmarks
\code{cg} and \code{ua}, particularly on the smaller problem sizes.  The
speedups decrease as the input class grows, to 1.6$\times$ at class B and
1.3$\times$ at class C on the same six kernels, because larger inputs put more
computation between barriers.  Larger machines see higher speedups, however: at
class C, on geometric mean over all nine kernels, \code{intel-192} reaches
speedup 1.19 against 1.03 for \code{intel-104}, and \code{arm-256} reaches 1.14
against 1.03 for \code{arm-80}.  We report classes A to D; the run time of the
larger class E is prohibitive at our repetition counts.  Since the two gates
are equivalent within a few percent, and \queuegate{} is generally ahead when
they differ, the rest of the evaluation reports \queuegate{} only, to save
space.  Full results are available in the supplementary material.

\subsection{\bigsys vs.~using a TCLock}
\label{sec:tclocks}

\begin{figure}[t!]
\centering
\includegraphics[width=\columnwidth]{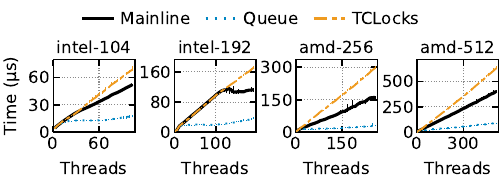}
\caption{Time per \code{pthread} barrier on the x86 machines, with a
TCLock~\cite{gupta2023tclocks} as the futex hash-bucket lock.}
\label{fig:tclocks}
\end{figure}

A natural question is whether a faster hash-bucket lock alone would be
sufficient to improve barrier performance.  To answer it, we replace the bucket
lock with a TCLock~\cite{gupta2023tclocks}, a state-of-the-art kernel lock that
uses delegation~\cite{lozi2012rcl,roghanchi2017ffwd} to improve performance.
The TCLock implementation supports only x86, so \autoref{fig:tclocks} repeats
the barrier benchmark of \autoref{barrier} on the four x86 machines.  The
faster lock, somewhat counterintuitively, makes the barrier slower: with all
hardware threads in use, the TCLock is behind mainline by 1.3$\times$ to
1.8$\times$, depending on the machine, and far behind \queuegate{}. The reason
is that a waiter commits to sleeping only when it rereads the futex word under
the bucket lock (\autoref{sec:futexes}).  A waiter that obtains the lock after
the last thread has updated the word sees the update and returns to user space
without sleeping, no matter how early it began acquiring the lock.  A faster
lock serves more waiters before the update, and thus, in our traces, far more
threads sleep under the TCLock than under mainline's qspinlock. Each extra
sleeper adds one wake-up to the serial wake path.  The same effect explains why
mainline's time per barrier plateaus at high thread counts on \code{intel-192}
in both \autoref{fig:tclocks} and \autoref{barrier}.  A thread sleeps only if
it obtains the qspinlock before the last thread updates the word.  At low
thread counts, the lock serves every waiter in time, so each added thread adds
a sleeper and the serial wake-up grows.  At high thread counts, the lock can no
longer keep up: the extra threads are served after the update and do not sleep,
so the number of sleepers, and with it the time per barrier, stops growing.

\subsection{\bigsys vs.~LLVM OpenMP barriers}
\label{sec:llvm}

We compiled the NAS applications of \autoref{sec:nas} with GCC, whose OpenMP
runtime's barrier issues a single wake-all.  LLVM's runtime instead wakes
barrier waiters through a tree, with a separate \code{FUTEX\_WAKE} call per
task.  \autoref{tab:llvm} compares the NAS kernels compiled with LLVM with the
NAS kernels compiled with GCC, with each compiler using its own OpenMP library.
LLVM's tree helps mainline on larger machines and hurts on others, but \sys
under GCC beats mainline LLVM everywhere, by 1.2 to 1.8$\times$ on geometric
mean.

\subsection{Ablation}
\label{sec:ablation}

We remove \sys's two mechanisms one at a time in \autoref{tab:ablation}: the
``No ab.''\ columns show \sys without the abort gate (\autoref{sec:skip}), and
the ``No wk.''\ columns show \sys without the parallel wake
(\autoref{sec:parallel}). Either change has a substantial performance impact;
removing the parallel wake eliminates almost all gains over the baseline, on
all machine and NAS kernel sizes.

To better understand the complementarity of the two mechanisms, we consider an
extract of an execution trace of \code{cg.A}, shown in \autoref{fig:traces}.
Thread executions are shown by horizontal grey lines, barriers by dotted
vertical lines, and waits by marks with various shapes, according to the
current barrier.  With mainline (\autoref{fig:traces}(a)), thread wakes occur
over a relatively long period, as they are triggered by the waker one by one.
This issue persists with only the abort gate (\autoref{fig:traces}(b)),
although threads that happen to be trying to acquire the bucket lock at the
time of the waker's attempt have their attempts aborted, and can cross the
barrier immediately (cf.\ the blue and red marks quite close to the
central barrier).  On the other hand, the tree wake (\autoref{fig:traces}(c))
converts the cloud of wake-ups to a well-synchronized pile (cf.\ 400s),
but aligning the waking threads then increases contention on the bucket lock in
the next barrier (cf.\ 500s, 600s).  Combining the mechanisms
(\autoref{fig:traces}(d)) provides the synchronized waking time of the tree
wake, with the avoidance of contention on the bucket lock of the abort.
Barriers are substantially shorter, improving overall performance.

\subsection{Oversubscription}
\label{sec:oversub}

\begin{figure}[t]
\centering
\includegraphics[width=\columnwidth]{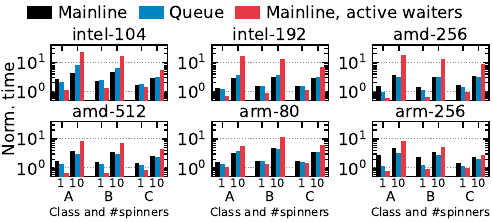}
\\[2pt]
{\scriptsize\setlength{\tabcolsep}{2pt}%
\begingroup
\def\sttblbody{%
\hline
&\code{intel-104}&\code{intel-192}&\code{amd-256}&\code{amd-512}&\code{arm-80}&\code{arm-256}\\\hline
Mainline A (s)&0.76&1.14&1.03&2.15&0.62&2.17\\
Mainline B (s)&2.55&2.66&2.31&4.20&2.63&6.70\\
Mainline C (s)&10.38&6.28&4.43&7.39&10.94&19.55\\
\hline
}%
\count255=0 %
\loop
\sbox0{\begin{tabular}{|l|c|c|c|c|c|c|}\sttblbody\end{tabular}}%
\advance\tabcolsep by \dimexpr(\columnwidth-\wd0)/14\relax%
\advance\count255 by 1 %
\ifnum\count255<8 %
\repeat%
\begin{tabular}{|l|c|c|c|c|c|c|}\sttblbody\end{tabular}%
\endgroup
}
\caption{The six barrier-intensive kernels at classes A, B, and C, while 1 or
10 spinner processes compete for the CPUs: geometric mean of the runtime,
normalized to mainline without spinners at the same class. Lower is better; log
scale.}
\label{fig:oversub}
\end{figure}

\autoref{fig:oversub} shows the impact of oversubscription: A NAS kernel runs
its threads on all CPUs of the machine while 1 or 10 independent load processes
spin unpinned on the same set of CPUs.  We compare \sys, with OpenMP
\code{passive} waiting, to mainline with either OpenMP \code{passive} or OpenMP
\code{active} waiting, illustrating sleeping or spinning waiting, respectively.
The NAS application is delayed when a load process preempts a thread during its
work, delaying the start of the next barrier, or while it enters or waits at a
barrier, delaying it in reaching the next barrier that the other threads have
already started.  Mainline \code{passive} shrinks that window to the cost of
taking the bucket lock and sleeping; it has the best performance.  On the other
hand, mainline \code{active} maximizes a thread's chance of being delayed by
preemption from entering the next barrier, by waiting using spinning. \bigsys
is sometimes slower than mainline \code{passive} because of its parallel wake:
a woken delegate must be scheduled before it can wake further threads, and may
wait behind the load processes for a CPU, whereas mainline's single waker is
already running.  The greatest impact is on NAS kernels in the A class with a
high rate of barriers.  For example, on \code{intel-104}, \code{ua} incurs a
slowdown of 5.6$\times$ with mainline \code{passive} and of 12.2$\times$ with
\sys \alttext{\code{passive}}{and \code{passive}}.  Mainline \code{active}
incurs a slowdown of 58.6$\times$.

\subsection{Other applications}
\label{sec:apps}

\begin{figure*}[t]
\centering
\includegraphics[width=\textwidth]{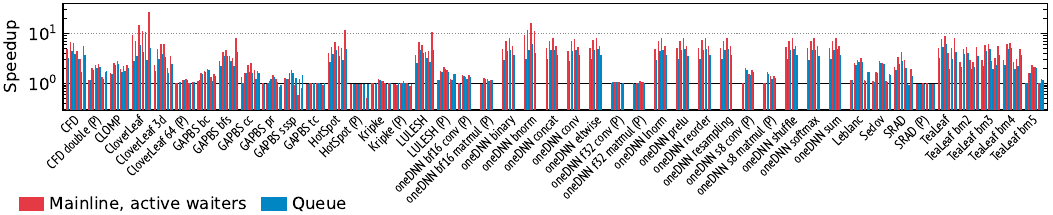}
\caption{Speedups over mainline with the passive (sleeping) wait policy, on
applications that use barriers.  Each application has one thin pair of bars per
machine, from left to right \code{intel-104}, \code{intel-192}, \code{amd-256},
\code{amd-512}, \code{arm-80}, and \code{arm-256}.  The y-axis is logarithmic,
and the black horizontal line marks a speedup of~1.  Red bars represent
mainline with spinning waiters (\code{OMP\_WAIT\_POLICY=active}), as a
baseline; blue bars are \queuegate{}, whose waiters sleep.  Runtimes are in the
supplementary material.  (P) marks the Phoronix Test Suite inputs;
``Leblanc'' and ``Sedov'' are the PENNANT inputs.}
\label{fig:apps}
\end{figure*}

Beyond NAS, \autoref{fig:apps} reports \sys's speedups on applications that use
barriers: benchmarks from Rodinia~\cite{che2009rodinia},
GAPBS~\cite{beamer2015gapbs}, and oneDNN~\cite{onednn}, as well as the proxy
applications clomp~\cite{bronevetsky2009clomp},
cloverleaf~\cite{mallinson2013cloverleaf}, kripke~\cite{kunen2015kripke},
lulesh~\cite{karlin2013lulesh}, pennant~\cite{ferenbaugh2015pennant}, and
tealeaf~\cite{mcintoshsmith2017tealeaf}.  Inputs are manually chosen to
illustrate the impact of frequent barriers.  For applications that are part of
the Phoronix Test Suite~\cite{phoronix}, we also use their inputs.  Command
lines are in the supplementary material. oneDNN is reported on the x86 machines
only: it does not target ARM, where some tests reject their arguments and
others run for hours. As in the oversubscription case (\autoref{sec:oversub}),
we compare the performance of \sys to that of mainline \code{active} and
mainline \code{passive}.  Mainline \code{active}, in the absence of
oversubscription, by making the transition to the next barrier instantaneous,
typically represents the best performance that the application can achieve,
given the work that it must perform.

\looseness-1
\autoref{fig:apps} shows that \sys often achieves substantial performance
improvements over mainline \code{passive}, the baseline (the horizontal line
at~1), and that it also often comes close to the performance of mainline
\code{active}: over the measured configurations, \sys is 2.1$\times$ faster
than mainline \code{passive} on geometric mean, with a maximum of 6.2$\times$
for TeaLeaf on \code{amd-256}, and reaches 78\% of the performance of
mainline \code{active}. As one example, consider Kripke; this application is
characterized by longer work phases, and thus the cost of the transition from
one barrier to the next has little impact on the overall running time.  Both
\sys and mainline \code{active} achieve little speedup.  As another example,
LULESH has data size 40, while LULESH (P) has data size 128. As
for the NAS kernel classes, the smaller data size gives more speedup, because a
greater portion of the running time is devoted to transitioning between
barriers.  Unlike Kripke, however, LULESH sees a speedup at both sizes,
and \sys achieves most of the performance of mainline \code{active}.

\subsection{Impact of parameters}
\label{sec:parameters}

\bigsys has three parameters: the wake batch $N$, the linger factor $\lambda$,
and the pool budget $\rho$.  All three are fixed across the kernels we
evaluate; we now examine their impact.

The {\bf wake batch} (\autoref{sec:parallel}) is $N = 4$.  We tried values
between 1 and 12 on the NAS applications, and overall the choice had almost no
impact; in a few cases, a larger or smaller value incurred some overhead, so we
chose $N = 4$.

The {\bf linger factor} (\autoref{sec:gates}) is $\lambda = 4$: a bucket's gate
deactivates after $\lambda\ncpu$ contended entries with no wake-all.  We have
not found a workload where its value has an impact, because deactivation only
helps a bucket that alternates between phases that include wake-alls and long
stretches during which the bucket is used without wake-alls.  For instance, an
application that alternates between going through many barriers and acquiring
locks only could potentially benefit from a fine-tuned linger factor.  However,
few applications have such phases, and only a subset of hash buckets would be
affected.

The {\bf pool budget} (\autoref{sec:queuegate}) is $\rho = 4$ cache lines.  The
more lines, the further apart \queuegate{}'s waiters spread, at a cost in
memory.  We chose a large $\rho$ value to minimize the possibility of conflicts
on the pool's words, and therefore differentiate \queuegate{} as much as
possible from \ticketgate{}, whose waiters all spin on a single line.
Consequently, the pool size is 512\,KB on our largest machine, \code{amd-512},
and 128\,KB on the smallest.  However, experiments on the NAS applications
showed that reducing the budget to a single cache line, $\rho = 1$, adds
negligible overhead (<1\%), so a quarter of this memory, 128\,KB on
\code{amd-512} down to 32\,KB, is sufficient to obtain similar performance.
Memory usage could be reduced further by sharing a single pool among all
processes, since the maximum number of live pool words depends on $\ncpu$, not
on the number of processes or threads; we leave this design for future work.

\section{Related Work}
\label{sec:related}

\paragraph{Scalable barriers.}
\looseness-1
In 1991, a study by Mellor-Crummey and Scott~\cite{mcs1991} discussed existing
spinning barriers that organize their waiters into trees, and proposed a new
one. \bigsys's parallel wake applies the same idea to blocking barriers.

\paragraph{Spinning versus blocking.}
The choice between spinning and blocking has mainly been studied for locks.
Laforet et al.~\cite{laforet2025flexguard} show that no static spin-then-block
budget suits all subscription levels, and propose FlexGuard, a lock design that
uses eBPF to block exactly when the lock holder is preempted.  FlexGuard
decides when a lock's waiters should block; \sys instead makes blocking cheaper
for the waiters of a wake-all, typically those of a barrier.

\paragraph{Futexes.}
Franke et al.~\cite{franke2002futex} introduced futexes, and
Drepper~\cite{drepper2011futex} describes their user-level contract.  Later
kernels added priority inheritance, requeue, \code{futex\_waitv}, and
per-process hash tables~\cite{siewior2025futexhash}, but kept the wake-all list
traversal under a lock followed by sequential wake-ups.  Real-time variants of
futexes have been explored in
LITMUS\textsuperscript{RT}~\cite{spliet2014rtfutex}. BCD~\cite{zhang2026bcd}
proposed having the thread that releases a contended user-level lock, at
\code{FUTEX\_WAKE}, execute the waiting threads' critical sections, a form of
delegation~\cite{lozi2012rcl,roghanchi2017ffwd,gupta2023tclocks}. BCD's authors
note that the futex bucket lock is a bottleneck, which \sys removes on the
wake-all path.

\paragraph{Scalable locking.}
\looseness-1
Many designs improve the throughput or fairness of contended locks, such as
queue locks~\cite{mcs1991,wang2016mcsguest}, shuffling
locks~\cite{kashyap2019shfllock}, asymmetry-aware locks~\cite{liu2022libasl},
locks for message-passing architectures~\cite{tang2019plock},
scheduler-cooperative locks~\cite{patel2020scl}, and delegation
locks~\cite{lozi2012rcl,roghanchi2017ffwd,gupta2023tclocks}; empirical studies
have compared lock variants~\cite{david2013everything,guiroux2016multicore}.
Other work makes blocking kernel primitives
NUMA-aware~\cite{kashyap2017blocking}, composes simple spinlock algorithms into
NUMA-aware lock algorithms, with a correctness argument checked by model
checkers~\cite{chehab2021clof}, partitions or replicates kernel data structures
to avoid shared locks~\cite{krieger2006k42,bhardwaj2021nros}, or replaces a
contended lock with a concurrent data structure~\cite{kim2025skiplist}.

\looseness-1
\bigsys lets a wake-all abort all lock acquisitions queued ahead of its own.
The abortable queue locks of Scott and Scherer~\cite{scott2001abortable} solve
a harder problem: any waiter may abandon its acquisition at any time.  Leaving
the middle of a linked queue requires handshakes with the neighboring waiters,
and the handshakes stall when a neighbor is preempted; the non-blocking
variants avoid the stall at the price of unbounded worst-case
space~\cite{scott2002nonblocking}.  \bigsys's gates support a single, weaker
operation, aborting every acquisition queued before a designated one, which a
ticket lock's implicit queue (used by both \ticketgate{} and \queuegate{})
provides in constant time.

\section{Conclusion}
\label{sec:conclusion}

We have presented \alttext{\sys, a}{a} redesign of the Linux futex wake-all
path. \bigsys lets a waker abort the acquisitions queued ahead of it on the
bucket lock through an abort gate, detaches the whole waiter set in constant
time, and distributes the wake-ups over the woken threads, turning the serial
wake-all into one with a logarithmic critical path.  Future work includes
further optimizing \sys on NUMA and heterogeneous machines, where the choice
and the order of the delegate wakers could take the distance and the speed of
the cores they wake into account.  On six Intel, AMD, and ARM servers, \sys
speeds up a blocking barrier by up to 8.7$\times$, the barrier-intensive NAS
kernels by 1.3$\times$ to 1.9$\times$ on geometric mean, and 45 barrier-heavy
applications by 2.1$\times$, up to 6.2$\times$, without slowing the workloads
that never issue a wake-all.

\bibliographystyle{ACM-Reference-Format}
\bibliography{paper}
\end{document}